\PassOptionsToPackage{top=2cm,bottom=2cm}{geometry}
\documentclass[3p, times,numbers]{elsarticle}
\PassOptionsToPackage{hypertexnames=false, colorlinks=true, allcolors=blue}{hyperref}
\usepackage[utf8]{inputenc}
\usepackage[T1]{font enc}

\usepackage{setspace}            
\usepackage{amsmath}
\usepackage{amssymb}
\usepackage{bm}
\usepackage{physics}     
\usepackage{mathrsfs}
\usepackage[normalem]{ulem}
\usepackage{float}
\usepackage{graphicx}
\usepackage{pgfplots}
\pgfplotsset{compat=1.18}
\usepackage{tikz}
\usepackage{float}
\usepackage{rotating}
\usepackage{caption}
\usepackage{subcaption} 
\usepackage{rotating}
\usepackage{makecell}
\usepackage{adjustbox}
\usepackage{changepage}
\usepackage{makecell}
\usepackage{booktabs}
\usepackage{multirow}
\usepackage{tabularx}
\usepackage{threeparttable}
\usepackage{array}
\usepackage{xurl}   
\usepackage{setspace}
\usepackage{soul}
\usepackage{comment}
\usepackage{lettrine}
\usepackage{changepage}
\usepackage{hyperref,xcolor}
\definecolor{blue}{RGB}{0, 50, 190}
\newcommand{\Rnum}[1]{\uppercase\expandafter{\romannumeral #1\relax}}

\usepackage{url}
\usepackage{cleveref}

\makeatletter
\renewcommand\NAT@open{\textcolor{blue}{[}} 
\renewcommand\NAT@close{\textcolor{blue}{]}} 
\renewcommand\NAT@sep{\textcolor{blue}{,}} 
\makeatother
\usepackage{ragged2e}
\usepackage{booktabs}
\usepackage{multirow}
\usepackage{amsmath}
\usepackage{makecell}
\usepackage{tabularx}
\journal{Journal of \LaTeX\ Templates}

\makeatletter
\AtBeginDocument{%
}
\makeatother

\newcommand{\figref}[1]{\hyperref[#1]{Figure~\ref*{#1}}}
\newcommand{\edfigref}[1]{\hyperref[#1]{Extended Data Fig.~\ref*{#1}}}
\newcommand{\eqsrefc}[1]{\hyperref[#1]{Eqs.~\ref*{#1}}}
\newcommand{\secref}[1]{\hyperref[#1]{Section~\ref*{#1}}}

\begin{document}
\singlespacing
\begin{frontmatter}
\title{\LARGE \textbf{Explainable Learning of Debye Temperature for Physics-Guided Materials Discovery}}
\author[a,b]{Shaswat Pathak}
\author[a]{Vardhman Dwivedi}
\author[a]{Albert Linda}
\author[a]{Somnath Bhowmick*\corref{cor}}
\ead{bsomnath@iitk.ac.in}

\address[a]{Department of Materials Science and Engineering, Indian Institute of Technology, Kanpur, Kanpur-208016, UP, India}
\address[b]{School of Physics, Universiti Sains Malaysia, Gelugor, Penang, 11700, Malaysia}


\begin{abstract}

The Debye temperature (\(\Theta_D\)) provides a characteristic energy scale for lattice dynamics and is linked to a wide range of thermodynamic and transport phenomena. Here, we develop an interpretable machine learning framework to identify the material descriptors governing \(\Theta_D\) and translate these relationships into quantitative design principles. Using data from more than 11,000 inorganic compounds, partial least squares regression first reduces more than 20 material properties to four governing descriptors: the shear modulus, Young's modulus, atomic volume, and density. The compact set enables symbolic regression using SISSO to yield an analytical scaling relation that recovers the established elastic Debye description while providing accurate predictions across chemically diverse materials and agreement with a broad experimental dataset. Critical-regime and principal-component analyses reveal that extreme \(\Theta_D\) values arise from distinct combinations of elastic stiffness, atomic packing, and mass density, with the high-\(\Theta_D\) regime confined to a narrow region of materials space. Guided by these design principles, targeted screening of the Open Quantum Materials Database identifies 23 dynamically stable high-$\Theta_D$ compounds, including transition-metal ceramics and UHTCs, with eight candidates having $\Theta_D>1000$ K. First-principles phonon calculations further reveal that high-\(\Theta_D\) can coexist with either high or strongly suppressed lattice thermal conductivity, depending on optical-phonon contributions and phonon scattering. This phonon diversity underlies a range of extreme thermal and mechanical properties across the predicted materials, including high thermal conductivity, superhardness, phonon-glass thermal transport, and thermoelectric functionality. The results establish an interpretable route from macroscopic elastic properties to targeted discovery of materials with extreme vibrational and thermal characteristics.

\end{abstract}

\begin{keyword}
Interpretable Machine Learning, Symbolic regression, Debye Temperature, Lattice Thermal Transport, Density Functional Theory, Phonon engineering, Material Discovery
\end{keyword}

\end{frontmatter}

\setstretch{1.15}
\section{Introduction}

Machine learning (ML) has emerged as a powerful paradigm for accelerated materials discovery, enabling rapid prediction of crystal structures~\cite{Cheng2022}, mechanical behavior~\cite{AlbertPhysRevB.109.214102}, microstructural evolution~\cite{10.1021/acsaenm.6c00545}, quantum phase transitions~\cite{Rem2019}, transport phenomena~\cite{Pimachev2021}, automated discovery of high-entropy alloys~\cite{LU2025101900} and superconductors~\cite{Pogue2023}, and development of ML interatomic potentials that rival ab initio accuracy for large-scale molecular dynamics~\cite{Chen2022}. However, many high-performing ML models remain difficult to interpret, limiting mechanistic understanding and reducing confidence in model-driven discovery~\cite{Krishnan2020}. This limitation is particularly important for lattice-dynamical properties, where predictive accuracy alone is insufficient without physically interpretable relations linking bonding, elasticity, and vibrational behavior. Recent advances in explainable artificial intelligence (XAI)~\cite{10908240}, including symbolic regression and physics-informed learning~\cite{ALIBAGHERI2026101971, Dean2023}, have demonstrated the potential to recover compact analytical descriptors and physically meaningful scaling laws directly from high-dimensional materials datasets. Nevertheless, generalizable interpretable frameworks for thermal and vibrational materials properties remain underdeveloped.

The Debye temperature ($\Theta_D$) is a fundamental descriptor of lattice dynamics, defining the characteristic phonon energy scale that marks the transition from classical to quantum thermal behavior in crystalline solids. It is defined as,
$\Theta_{D} = hv_m/{k_B\lambda_{\rm min}}$,
where $h$ is the Planck constant, $k_B$ is Boltzmann's constant, $v_m$ is the average phonon (sound) velocity, and $\lambda_{\rm min}$ is the minimum phonon wavelength. Through its connection to elastic sound velocities and vibrational spectra, $\Theta_D$ links atomic-scale dynamics with a wide range of macroscopic properties, including specific heat, lattice thermal conductivity, melting behavior, superconductivity, and anharmonic stability. Consequently, $\Theta_D$ has long served as an important metric for understanding phonon-mediated phenomena. For example, it has been used to guide the design of thermal barrier coatings~\cite{ZeraatiPhysRevMaterials.8.033601, PAN202020032}, to improve phonon transmission and reduce Kapitza resistance~\cite{LyeoPhysRevB.73.144301}. In low-dimensional systems---ranging from silicon nanowires and Au/Si nanostructures to layered materials---$\Theta_D$ provides insight into phonon confinement, size-dependent thermal transport, and thermoelectric performance~\cite{Dechaumphaidoi:10.1021/nl500127c, HUANG20084470, Hochbaum2008}. It is associated with Cooper-pair formation in cuprates and informs the design of higher-temperature superconductors through electron--phonon coupling~\cite{RAbd-Shukor_2002, BAI2024101384}. More broadly, the Debye temperature serves as a proxy for bonding strength in crystalline solids~\cite{Denault10.1021}. It is further used to estimate thermodynamic quantities, including entropy and enthalpy, for a wide range of materials~\cite{YANG20191076, JIANG202015104}, as well as to characterize the thermodynamic stability of quantum topological phases in 2D materials such as ScV$_6$Sn$_6$~\cite{NWAOGBO2025101780}.

Despite its central role, the rapid and interpretable prediction of the Debye temperature---and the thermal properties it governs---remains challenging. First-principles evaluation of vibrational properties is computationally demanding, particularly when applied to the large chemical and structural space required for materials discovery. Although conventional data-driven models can provide accurate predictions without revealing the physical descriptors governing \(\Theta_D\), they therefore have limited usefulness for rational materials design. Here, we address this challenge by asking whether the dominant material parameters that control \(\Theta_D\) can be identified directly from large-scale materials data and expressed in a compact analytical relation. To this end, we combine partial least-squares (PLS) analysis with symbolic regression using the sure-independence-screening and sparsifying-operator (SISSO) approach, followed by critical-regime analysis (CRA) and principal-component analysis (PCA). Unlike conventional black-box models, the proposed framework simultaneously delivers predictive accuracy, analytical interpretability, and physically actionable principles for targeted material design. Furthermore, the methodology is extended to related lattice-governed properties, including specific heat and lattice thermal conductivity, demonstrating its broader applicability to coupled thermal and transport phenomena.


Using materials data from the Materials Project and AFLOW, we identify a small set of elastic, structural, and mass-related descriptors that capture the dominant variation in \(\Theta_D\) across chemically diverse crystalline materials. The resulting symbolic relation provides a compact representation similar to the established elastic Debye description, enabling targeted screening of materials with extreme vibrational energy scales. CRA and PCA are then used to identify the regions of materials space associated with high and low \(\Theta_D\), providing design rules for materials discovery. These rules are applied to identify promising high-\(\Theta_D\) candidates in the Open Quantum Materials Database (OQMD), leading to the discovery of novel ultra-high-temperature ceramics (UHTCs) and transition-metal ceramics, which are subsequently examined with first-principles calculations and phonon spectra. The identified compounds are further classified by their emergent functionalities, including lightweight, high-thermal-conductivity ceramics, phonon-glass thermoelectric candidates, thermal barriers, and superhard protective coatings. Together, these results establish a direct connection between elastic and structural descriptors and the characteristic energy scale of lattice vibrations, while clarifying the distinct role of phonon spectra in determining thermal transport. We further extend the symbolic-learning framework to room-temperature specific heat and lattice thermal conductivity, demonstrating its broader utility for connecting interpretable materials descriptors with lattice-dynamical and thermal properties.


\section{Method}

\subsection{Materials Dataset and Statistical Analysis}
\label{2.1}
\begin{figure*}
\centering
\fbox{\includegraphics[width=0.98\linewidth]{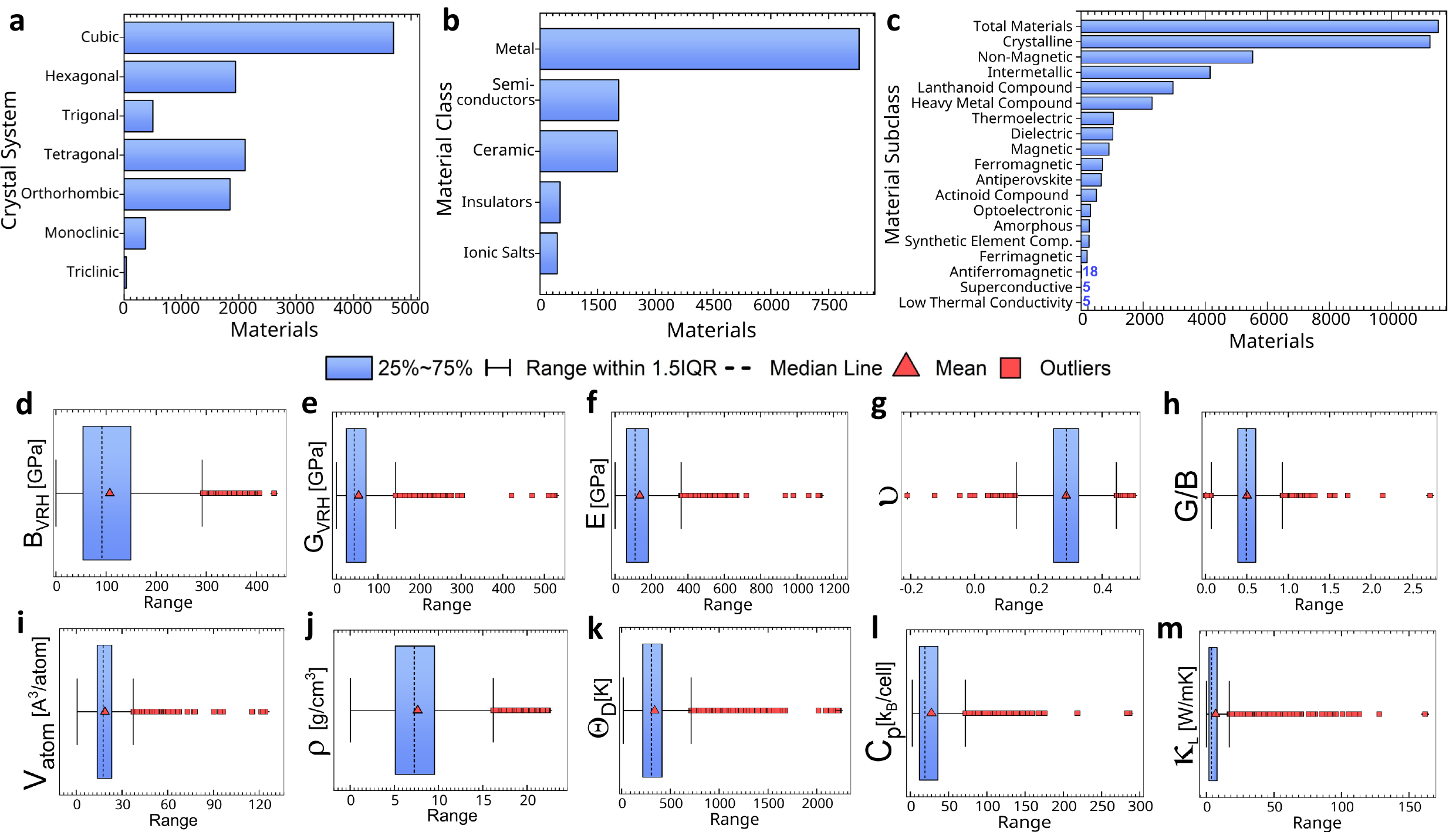}}
\caption{\justifying\footnotesize {Statistical overview of the materials dataset.} Classification of dataset according to (a) crystal system, (b) material class, and (c) material subclass. Box plots showing the distributions of key thermomechanical properties across the dataset: (d)~bulk modulus~[$B_{\text{VRH}}$], (e)~shear modulus~[$G_{\text{VRH}}$], (f)~Young’s modulus~[$E$], (g)~Poisson’s ratio~[$\nu$], (h)~Pugh ratio~[$G/B$], (i)~volume per atom~[$V_{atom}$] (j)~mass density~[$\rho$] (k)~Debye temperature~[$\Theta_D$], (l)~heat capacity at 300~K~[$C_p$], and (m)~lattice thermal conductivity at 300~K~[$\kappa_{L}$]. Boxes indicate the interquartile range (IQR), center lines denote medians, whiskers extend to 1.5$\times$ IQR, and points represent outliers. Most properties exhibit positive skewness, with high-end outliers. Poisson’s ratio shows low-end outliers.} 
\label{fig:1}
\end{figure*}

To establish a robust foundation for physics-guided modeling and machine learning, we curate a large dataset drawn from the Materials Project (6,432)~\cite{Horton2025, Petretto2018} and AFLOW (5,077)~\cite{ToherPhysRevB.90.174107, ToherPhysRevMaterials.1.015401}, spanning a broad range of crystal structures, chemistry, and properties, and providing comprehensive coverage of materials space for generalizable predictive frameworks. Structural diversity is illustrated in \autoref{fig:1}(a), where cubic compounds dominate (4,694 entries), followed by tetragonal (2,111), hexagonal (1,941), and orthorhombic (1,847) systems, with additional representation from trigonal, monoclinic, and triclinic phases. The distribution of material classes [\autoref{fig:1}(b)] is led by metals (8,292 entries), alongside a substantial subset of ceramics (2010), and semiconductors (2,044), followed by ionic conductors and insulators. Subclass distributions [\autoref{fig:1}(c)] further demonstrate coverage across nearly every technologically relevant category. 
This breadth enables cross-domain transferability, making the dataset a versatile platform for both fundamental materials research and ML-driven discovery. 

A central strength of the dataset lies in its comprehensive inclusion of fundamental mechanical, thermodynamic, and transport properties. The statistical distributions of representative properties are shown in \autoref{fig:1}(d--m), with numerical details provided in Table~S1 of the Supplementary Information (SI). To obtain deeper insights, a Pearson correlation analysis is performed as a first step to assess the degree of relationships among the input variables and the target properties. The resulting correlation trends [Figure~S1, SI] are subsequently used to guide the analyses presented in later sections.

\subsection{Partial least squares regression for feature selection}
\label{2.2}
Partial least squares regression (PLS) is a supervised dimensionality-reduction technique that identifies latent directions in the descriptor matrix $\mathbf{X}\in\mathbb{R}^{n\times p}$, containing $n$ data points and $p$ descriptors, that maximize covariance with the target property $\mathbf{y}\in\mathbb{R}^{n}$. For each latent component $k$, PLS constructs paired score vectors $\mathbf{t}_k$ and $\mathbf{u}_k$ for the descriptor and response spaces, respectively, by optimizing the corresponding projection weight vectors, $\mathbf{w}_k$ and $\mathbf{q}_k$, to maximize their covariance using the nonlinear iterative partial least squares (NIPALS) algorithm ~\cite{Abdi2010},
\begin{subequations}
\label{eq:pls}
\begin{align}
\mathbf{t}_k &= \mathbf{X}\mathbf{w}_k, \quad \mathbf{u}_k = \mathbf{y}\mathbf{q}_k,
\label{eq:pls1}\\[4pt]
\max_{\mathbf{w}_k,\mathbf{q}_k} \;
\mathrm{Cov}(\mathbf{t}_k,\mathbf{u}_k)
= 
&\max_{\mathbf{w}_k,\mathbf{q}_k} \;
\mathbf{w}_k^{\mathsf T}\mathbf{X}^{\mathsf T}\mathbf{y}\,\mathbf{q}_k,
\quad
\text{subject to } \|\mathbf{w}_k\|_2 = \|\mathbf{q}_k\|_2 = 1 .
\label{eq:pls2}
\end{align}
\end{subequations}
The resulting latent representation and the corresponding linear prediction are expressed as, 
\begin{subequations}
\label{eq:pls34}
\begin{align}
\mathbf{X} = \mathbf{T}\mathbf{P}^{T}+ & \mathbf{E}_X, \qquad \mathbf{y}=\mathbf{U}\mathbf{Q}^{T}+\mathbf{E}_y,
\label{eq:pls3}\\[4pt]
\hat{\mathbf{y}} &= \mathbf{X}\mathbf{B}_{\mathrm{PLS}}+\mathbf{b}_0,
\label{eq:pls4}
\end{align}
\end{subequations}
where $\mathbf{T}$ and $\mathbf{U}$, $\mathbf{P}$ and $\mathbf{Q}$ are score and loading matrices, respectively and $\mathbf{E}_X$ and $\mathbf{E}_y$ represent residuals with $\mathbf{B}_{\mathrm{PLS}}=\mathbf{W}(\mathbf{P}^{T}\mathbf{W})^{-1}\mathbf{Q}^{T}$~\cite{PLSR_explanation_Garthwaite01031994}. Here, the loading matrix $\mathbf{P}$ directly relates the original descriptors to the latent components, so that the magnitude of a loading coefficient, $L_{jk}$, provides a direct measure of the contribution of the $j$-th descriptor to the $k$-th latent component. The incremental variance by a component is quantified by $\Delta R^2_{\mathrm{PLS},k}=R^2_k-R^2_{k-1}$, providing a measure of the additional target variation captured by adding that component. Descriptors can therefore be ranked in descending order of their loading magnitudes, from the best PLS component to the least, and subsequently examined by nested linear regression (NLR) to identify physically significant descriptors while monitoring multicollinearity. 

Before PLS analysis, all descriptors are standardized to a zero mean and unit variance. Model hyperparameters are optimized by 5-fold cross-validation, with the number of latent components selected based on predictive performance. The optimized model uses 500 iterations, a convergence tolerance of $10^{-8}$, and $k=5$ latent components; these settings ensure numerical convergence of the NIPALS solver. Components satisfying $\Delta R^2_{\mathrm{PLS}}>0.05$ are retained, and descriptors with $|L|\geq0.10$ within these components are identified as principal contributors to the target property. The selected descriptors are ranked by absolute loading magnitude and sequentially evaluated by NLR to assess variations in cumulative predictive contribution.  

\subsection{Sparsity-constrained symbolic regression through SISSO algorithm}
\label{2.3}
Symbolic regression is an interpretable ML technique that discovers analytical expressions relating input variables to a target property. The Sure Independence Screening and Sparsifying Operator (SISSO) is a compressed-sensing-inspired symbolic regression framework specialized for predicting materials properties. It operates in two stages. First, given $d$ primary features $\{\phi_1, \phi_2, \ldots, \phi_d\}$, a hierarchical feature library is built by applying unary ($\exp$, $\sqrt{\cdot}$, $(\cdot)^{-1}$, $(\cdot)^2$) and binary ($+$, $-$, $\times$, $/$) operators, with a feature complexity $C_f$ controlling the number of operators applied (e.g., $C_f=0$ for $E$; $C_f=2$ for $(G_{\mathrm{VRH}}+E)/\sqrt{\rho}$). Dimensional consistency is enforced during descriptor construction, restricting algebraic operations to physically meaningful combinations. Sure independence screening ranks the resulting billions of candidates features according to their absolute correlation with target, after which the sparsifying operator identifies a low-dimensional representation by solving an $\ell_0$-regularized regression problem over the top-ranked subset~\cite{SISSOPhysRevMaterials.2.083802},
\begin{equation} \hat{\boldsymbol{\beta}}_{\ell_0} = \arg\min_{\boldsymbol{\beta}} \|\mathbf{y}-\Phi\boldsymbol{\beta}\|_2^2 \quad\text{subject to}\quad \|\boldsymbol{\beta}\|_0\leq K, \label{eq:sisso_opt} \end{equation} where $\Phi$ is the candidate-feature matrix, $\boldsymbol{\beta}$ contains the regression coefficients, and $K$ controls the number of retained terms. The $\ell_0$ constraint enforces parsimony, preventing overfitting and multicollinearity. In this work, SISSO is applied exclusively to PLS-selected features using the operator set $\{+, -, \times, /, \exp, e^{-(\cdot)}, (\cdot)^{-1}, (\cdot)^{2}, (\cdot)^{3}, (\cdot)^{6}, \sqrt{\cdot}, \sqrt[3]{\cdot}, |\cdot|, \sin(\cdot), \cos(\cdot)\}$ with $C_f \leq 7$, restricting descriptor construction to a scalar form ($\mathrm{dim}=1$) with a single regression coefficient and intercept. A dedicated Python post-processing tool validates the derived expressions: given the selected descriptors, symbolic equation, and fitted coefficients, it generates predicted values, a parity plot, and standard metrics (RMSE, MAE, $R^2$, and maximum error), along with predictive uncertainty estimated via conformal prediction~\cite{Angelopoulos_conformal} using nonconformity scores $s_i = |y_{\mathrm{actual}} - y_{\mathrm{predicted}}|$ at a significance level of $\alpha = 0.05$. 

\subsection{Principal Component Analysis for Physics-Guided Materials Screening}
\label{2.4}
To extract mechanistically interpretable structure–property relationships from high-dimensional descriptor space, we develop a four-stage physics-guided PCA framework. 

Stage 1--Latent-descriptor space construction via eigenvector decomposition: The retained descriptor matrix (post PLS) $\mathbf{X} \in \mathbb{R}^{n \times p}$, with $n$ compounds and $p$ relevant descriptors, is standardized to zero mean and unit variance. The latent subspace is constructed via eigen-decomposition of the sample covariance matrix $\mathbf{C}$
\begin{equation}
    \mathbf{C}\mathbf{w}_k = \lambda_k \mathbf{w}_k \implies \mathbf{C} = \frac{1}{n-1} \mathbf{X}^\top \mathbf{X},
\end{equation}
where $\mathbf{w}_k$ is the $k$-th eigenvector of $\mathbf{C}$, defining a principal direction in descriptor space, and $\lambda_k$ is its associated eigenvalue quantifying the captured variance. The latent scores, $\mathbf{T} = \mathbf{X}\mathbf{W}, \quad \mathbf{W} = [\mathbf{w}_1, \mathbf{w}_2, \ldots, \mathbf{w}_K]$, give compound coordinates along principal axes, while the loadings $\mathbf{W}$ reveal how correlated structural, chemical, and bonding descriptors contribute to each direction. Explained variance ratios determine the number of retained components.

Stage 2--Latent space mapping and clustering: Latent scores $\mathbf{T}$ are projected onto significant components to reveal structure–property correlations. For compound $i \in n$, the inter-compound similarity is quantified using Euclidean distance from latent coordinate $\mathbf{t}_i$, as $d_{ij} = \|\mathbf{t}_i - \mathbf{t}_j\|_2.$. Visualizing these coordinates in the reduced latent space identifies coherent material families, boundary systems, and outliers.

Stage 3--Property field projection: Compounds are binned along each principal component, and for each bin $k$, the mean $\mu_y(k)$, standard deviation $\sigma_y(k)$, 10$^{th}$ and 90$^{th}$ percentile [$q_{10}(k)$ and $q_{90}(k)$] of the target property are computed to separate stable trends from noise. Component relevance is assessed by comparing the materials count distribution of the latent component, interpolated via spline-smoothed density profiles, with the target property material distribution. Continuous property space is constructed via linear interpolation over irregular compound distributions, from which contour maps are generated to analyze monotonic/non-monotonic gradients and regions of extremal or transitional response.

Stage 4--Threshold-based bifurcation and screening: Extreme response regimes are identified by threshold-based partitioning of the target property, where for a prescribed threshold $(y_{\mathrm{thr}})$, the dataset is divided into subsets $\mathbf{S}{<}(y_{\mathrm{thr}}) = {i \mid y_i < y_{\mathrm{thr}}}$ and $\mathbf{S}{>}(y_{\mathrm{thr}}) = {i \mid y_i > y_{\mathrm{thr}}}$, and the threshold is swept across predefined lower and upper ranges~\cite{Hastie2001ESL}. Descriptor-wise extrema $x_j \in [\min_j(y_{\mathrm{thr}}),\ \max_j(y_{\mathrm{thr}})]$ are recomputed empirically for each subset of PLS-selected descriptors, $j$, defining threshold-dependent admissible intervals without assuming an explicit functional form. As the threshold varies, the evolution of these intervals delineates nonparametric bifurcation boundaries between low- and high-performance regimes, revealing systematic redistribution of features across extremes. 

First-principles calculations are performed within the framework of density functional theory (DFT) as implemented in the Vienna ab initio Simulation Package (VASP)~\cite{PhysRevB.54.11169}, using a plane-wave basis set (kinetic energy cutoff $550$~eV) and PAW-PBE pseudopotentials~\cite{PhysRevB.50.17953}. Atomic positions and lattice parameters are relaxed using a conjugate-gradient algorithm, until the residual forces on all atoms are below $0.01$~eV/$\text{\AA}$ and total energy change between successive electronic iterations is less than $10^{-6}$~eV. Brillouin-zone integrations are performed using uniformly spaced k-point meshes defined by a reciprocal-space resolution of $0.2~ \text{\AA}^{-1}$. Elastic constants are calculated using the energy–strain approach as implemented in VASPKIT~\cite{WANG2021108033}. Small finite deformations are applied to the fully relaxed equilibrium structures under three-dimensional periodic boundary conditions. For each independent strain mode, a set of seven symmetric strain amplitudes ranging from $-0.015$ to $+0.015$ is imposed to ensure the validity of the harmonic elastic regime. Static total-energy calculations are performed with the strained lattice held fixed. The resulting energy–strain relationships are fitted to a second-order polynomial, from which the corresponding elastic stiffness coefficients are extracted. These stiffness coefficients are subsequently used to estimate the elastic moduli using the Voigt–Reuss–Hill approximation~\cite{hill} (see Section S2, SI). The resulting bulk modulus ($B$) and shear modulus ($G$) are further used to estimate Vickers hardness through empirical models based on bond resistance, bond strength, and bond electronegativity relationships~\cite{TIAN201293}, with additional corrections accounting for Hall–Petch strengthening and quantum confinement effects in nanocrystalline materials.

Phonon dispersion curves are obtained using the phonopy~\cite{phonopy-phono3py-JPSJ}. A $2 \times 2 \times 2$ supercell constructed from the fully relaxed equilibrium structure is used to extract harmonic force constants (FC2), computed from the displaced supercell configurations using the finite-displacement supercell method. For each displaced configuration, static electronic-structure calculations are performed using VASP, with a stronger energy convergence criterion $10^{-8}$~eV, to ensure accurate force evaluation. For the triclinic BeB$_{12}$N$_2$ structure, lattice-dynamical properties are instead computed via DFPT~\cite{RevModPhys.73.515}. The resulting force constants are used to construct the dynamical matrix and obtain phonon dispersion relations. 
The same $2 \times 2 \times 2$ supercell is further used for evaluating third-order interatomic force constants (FC3) for TiBeC using the phono3py~\cite{phonopy-phono3py-JPSJ}, with the finite-displacement supercell method ~\cite{PhysRevLett.78.4063}. Hellmann--Feynman forces are computed for 2610 displaced supercell configurations to extract the FC3. These anharmonic force constants are combined with the previously obtained harmonic FC2 to solve the phonon Boltzmann transport equation (BTE) under the relaxation time approximation. The lattice thermal conductivity [$\kappa_{xx}$, $\kappa_{yy}$, $\kappa_{zz}$, and $\bar{\kappa}=\frac{1}{3}\left(\kappa_{xx} + \kappa_{yy} + \kappa_{zz}\right)$] is then computed by iteratively solving the linearized BTE on a dense $23 \times 23 \times 23$ $\mathbf{q}$-point mesh.

\section{Results}

\subsection{Accelerated Property Prediction via Interpretable ML}
\label{3.1}
In this section, we employ two complementary techniques -- Partial Least Squares (PLS) regression for dimensionality reduction and Sure Independence Screening and Sparsifying Operator (SISSO) based symbolic regression to derive a compact analytical expression for the Debye temperature. The resulting expression is benchmarked against theoretical law and experimental data. 

\subsubsection{PLS Regression}

To identify the most influential physical descriptors of $\Theta_D$, we employ partial least squares (PLS) regression as a supervised dimensionality-reduction tool. PLS constructs orthogonal latent vectors that maximize the covariance between the descriptor matrix $\mathbf{X} \in \mathbb{R}^{n\times p}$ and the target $\mathbf{y} \in \mathbb{R}^{n}$. The optimized PLS regression model with 5 latent components achieves a cross-validated $R^2 = 0.8416$ with an RMSE of $66.2$~K. However, in this work, PLS is used not as a predictive model but rather as an interpretable framework for feature-relevance analysis [Section~\ref{2.2}]. Decomposition of the learned components reveals the original descriptors that most strongly govern variations in $\Theta_D$.

\begin{figure*}
\centering
\fbox{\includegraphics[width=0.98\linewidth]{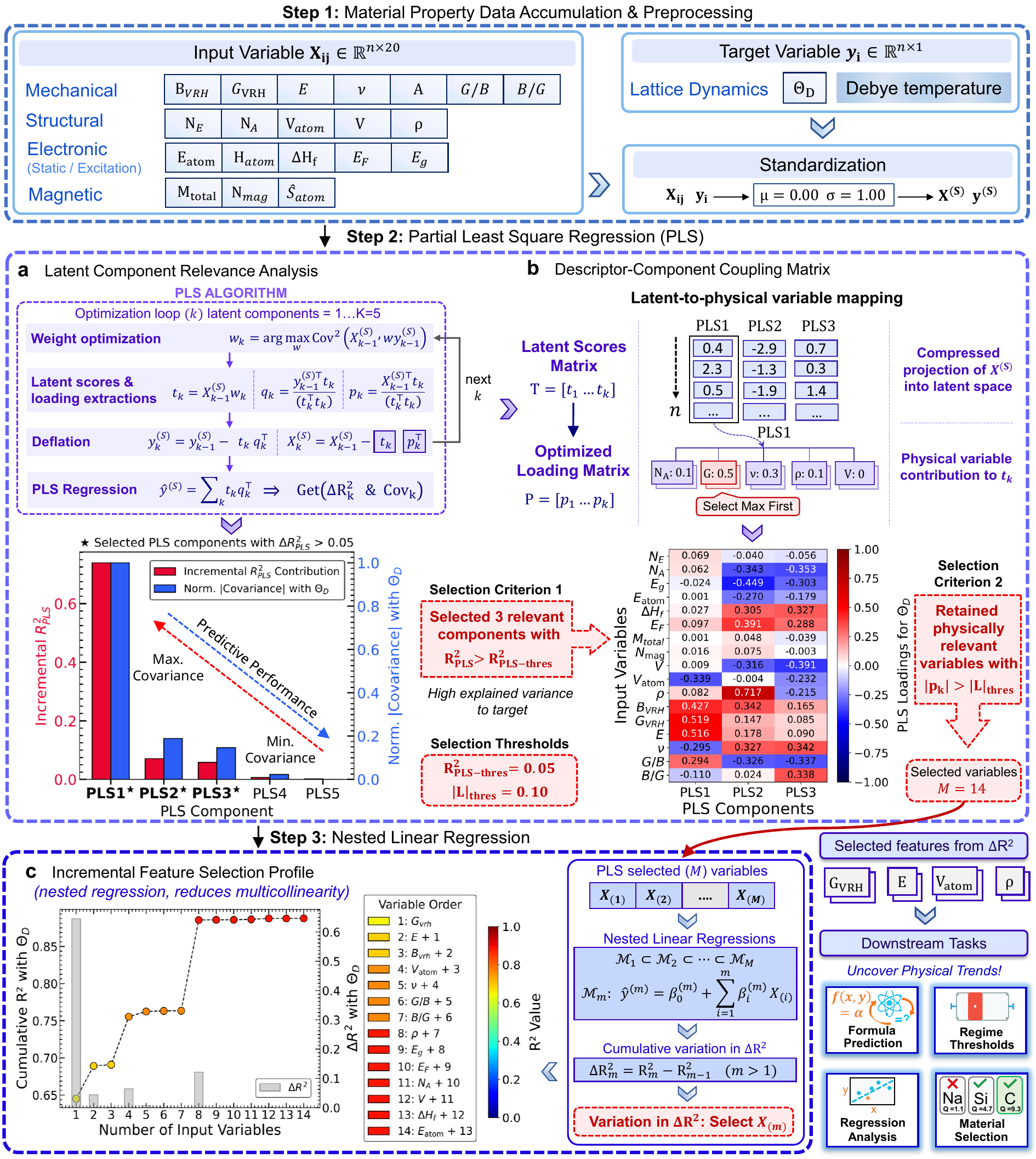}}
    \caption{\justifying\footnotesize {PLS-based feature selection workflow for identifying key material descriptors governing Debye temperature.} {(a)} Latent component relevance analysis: Bar plot showing the incremental contribution to $R^2_{PLS}$ (red) and the normalized covariance with $\Theta_D$ (blue) across PLS components. Components with an incremental $R^2_{PLS} > 0.05$ are considered significant. {(b)} Descriptor-Component Coupling Matrix: Heatmap of PLS loading weights linking predictor variables to latent components. Features are arranged in descending order of their absolute loadings, and those with values exceeding 0.1 are retained. {(c)} Incremental Feature Selection Profile: The profile tracks how predictive accuracy increases as descriptors are added sequentially to a nested linear regression. Gray bars represent the incremental gain in predictive performance ($\Delta R^2$) contributed by each additional variable and reveal multiple saturation points beyond which additional variables do not improve performance. Finally, four variables are retained ($G_{VRH}$, $E$, $V_{atom}$, $\rho$), as their inclusion result in significant variation in $\Delta R^2$.}
    \label{fig:2}
\end{figure*}

The latent-component relevance analysis in \autoref{fig:2}(a) evaluates each PLS component using two metrics: the incremental increase in the coefficient of determination ($\Delta R^2_{PLS}$) and the normalized absolute covariance with $\Theta_D$. Whereas $\Delta R^2_{\text{PLS}}$ quantifies the predictive contribution, the normalized covariance reflects the direct association with the target, independent of the variance explained. The first three components together account for more than $95\%$ of the total variance in $\Theta_D$; accordingly, PLS1–PLS3 ($\Delta R^2_{\text{PLS}} > 0.05$ with significant covariance) are retained to ensure a statistically and physically meaningful reduced representation.

To reconnect the latent space with physically interpretable variables, the PLS loading weights are examined. Because the latent projections are constructed to maximize covariance with $\Theta_D$, descriptors with higher absolute loadings ($|L|$) represent the dominant physical drivers of the predicted property, and only features satisfying $|L| \geq 0.10$ are retained. As shown in the descriptor–component coupling matrix in \autoref{fig:2}(b) and summarized in Table~S2, SI, PLS1 is governed primarily by mechanical descriptors, with dominant contributions from $G_{\mathrm{VRH}}$, $E$, and $B_{\mathrm{VRH}}$. PLS2 is controlled largely by electronic and structural variables, including $\rho$, $E_{\mathrm{g}}$, and $E_{\mathrm{F}}$. PLS3 exhibits partial overlap between mechanical and structural terms, with moderate contributions from $V$, $B/G$, $G/B$, $\nu$, and $\Delta H_f$; however, these descriptors are already captured in earlier components.

Combining significant variables from PLS1–PLS3 yields 14 physically meaningful descriptors. To obtain a compact and interpretable subset, features are introduced sequentially, prioritizing those from PLS1, then PLS2, in descending order of absolute loading magnitude. At each step, a nested linear regression is performed [\autoref{fig:2}(c)], and the cumulative $R^2$ and incremental gain $\Delta R^2$ with respect to $\Theta_D$ are monitored to quantify the explanatory power of introducing additional features while avoiding redundancy. The shear modulus $G_{\mathrm{VRH}}$ alone accounts for $\sim 0.65$ of the variance; adding $E$ ($\Delta R^2 = 0.044$) and $V_{\mathrm{atom}}$ ($\Delta R^2 = 0.064$) increases $R^2$ to $\sim 0.75$. In contrast, $B_{\mathrm{VRH}}$, $\nu$, and $G/B$ contribute negligibly ($\Delta R^2 < 0.01$), reflecting multicollinearity with $G_{\mathrm{VRH}}$ and $E$. A substantial increase to $R^2 \approx 0.90$ occurs upon inclusion of $\rho$ ($\Delta R^2 = 0.122$), highlighting its non-redundant role despite its weak Pearson correlation with $\Theta_D$ [Figure~S1, SI]. No further improvement is obtained with additional features, yielding an optimal four-descriptor set—$G_{\mathrm{VRH}}$, $E$, $V_{\mathrm{atom}}$, and $\rho$—that provides a minimal yet physically interpretable basis for modeling $\Theta_D$.

\subsubsection{Symbolic regression with SISSO}

\begin{figure}
\centering
\fbox{\includegraphics[width=0.973\linewidth]{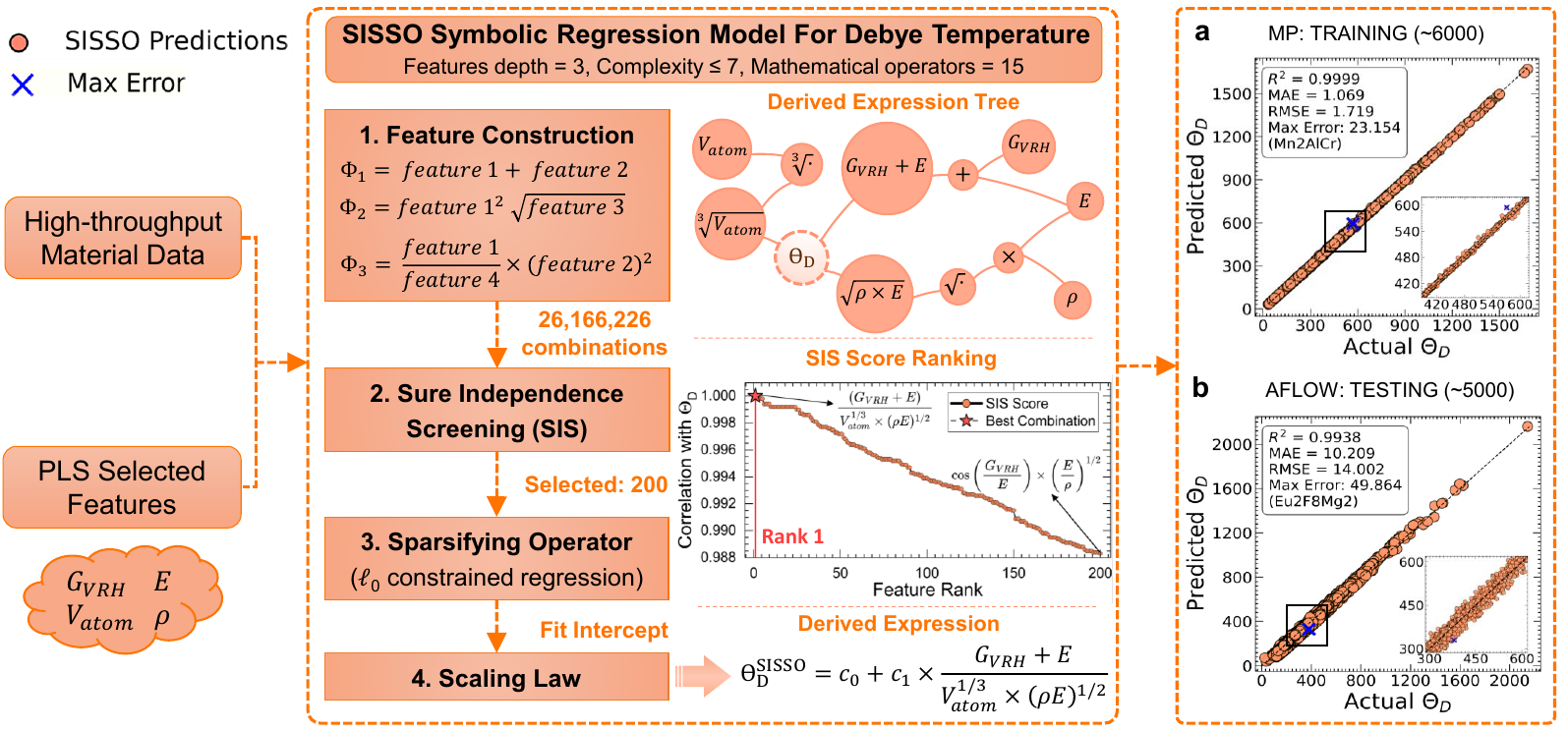}}
\caption{\justifying\footnotesize {Symbolic regression workflow using SISSO for predictive modeling of $\Theta_D$.} Following PLS–based feature screening, the key descriptors ($G_{\mathrm{VRH}}$, $E$, $V_{\mathrm{atom}}$, and $\rho$) are used in the SISSO algorithm to construct a compact, physically interpretable analytical expression for $\Theta_D$. The workflow proceeds in four steps: (1) feature construction by combining descriptors with 15 operators, yielding $\sim$26~million term combinations; (2) sure independence screening, ranks these terms by correlation with $\Theta_D$ and retains the top 200; (3) sparsification via $\ell_0$ regression identifies the optimal low-dimensional model; and (4) intercept fitting to establish the final scaling law. Parity plots show excellent agreement, highlighting the high accuracy, generalization, and robustness of the SISSO-derived relation. {(a)} training set from the Materials Project ($\sim$6000 compounds) and {(b)} independent test set from AFLOW ($\sim$5000 compounds), with insets showing zoomed views.}
\label{fig:3}
\end{figure}

Building on the PLS screening, the four key descriptors—$G_{\mathrm{VRH}}$, $E$, $\rho$, and $V_{\mathrm{atom}}$—are used as inputs to the Sure Independence Screening and Sparsifying Operator (SISSO) symbolic regression framework~\cite{SISSOPhysRevMaterials.2.083802}.  PLS-based feature pre-selection provides an interpretable pathway for dimensionality reduction while mitigating multicollinearity, ensuring a tractable search focused on physically meaningful functional forms by suppressing spurious correlations. As outlined in Section~\ref{2.3}, SISSO constructs a hierarchical feature space by recursively combining these variables using algebraic operators, generating a vast number of candidate expressions of controlled complexity that are subsequently screened for their covariance with the target property.  Because these selected descriptors capture complementary contributions from elastic stiffness, mass density, and atomic packing, the SISSO analysis aims to reveal the intrinsic scaling relation that governs $\Theta_D$. The resulting SISSO-derived expression is,
\begin{equation}
\label{eq3}
\boxed{\;\displaystyle
\Theta_D^{\mathrm{SISSO}}
= 150.054 \times
\left(\frac{1}{V_{\mathrm{atom}}}\right)^{1/3}
\left(\frac{1}{\rho}\right)^{1/2}
\left[
\frac{G_{\mathrm{vrh}} + E}{E^{1/2}}
\right]
- 0.691.
\;\vphantom{\rule{8pt}{18pt}}\;}
\end{equation}
The pre-factor is 150 K.s, as $\Theta_D^{\mathrm{SISSO}}$ is in Kelvin, $V_{\mathrm{atom}}$ in \AA$^3$/atom, $\rho$ in g/cm$^3$, and the elastic moduli ($G_{\mathrm{VRH}}$, $E$) in GPa.

\autoref{fig:3} summarizes the SISSO modeling workflow and the corresponding parity plots comparing predicted and reference $\Theta_D$. Trained on the Materials Project dataset, the model achieves near-perfect agreement with $R^2 = 0.9999$, MAE = 1.070~K, and RMSE = 1.719~K, with a maximum absolute deviation of 23.154~K. Conformal prediction intervals are computed to quantify predictive uncertainty for $\Theta_D$ in new materials within the Materials Project dataset, yielding uncertainty bounds of $\pm 3.15$~K at 95\% coverage. To assess transferability, the derived relation (\autoref{eq3}) was evaluated on an independent AFLOW dataset of $\sim 5000$ compounds, with only 17.1\% overlap from the Materials Project training set [Figure~S2, SI]. As shown in \autoref{fig:3}(b), the model maintains strong predictive performance across the full $\Theta_D$ range, yielding $R^2 = 0.9938$, MAE = 10.209~K, RMSE = 14.002~K, and a maximum absolute deviation of  49.864~K; with prediction interval uncertainty bounds of $\pm 32.79$~K at 95\% coverage. Compared with the optimized PLS model (cross-validated RMSE = 66.19~K), the SISSO-derived expression reduces the prediction error by 78.8\%, representing a substantial gain in accuracy while preserving a compact and physically transparent analytical form. 

\subsubsection{Data Driven Discovery of Classical Model}
To validate the SISSO prediction, we compare it with Anderson’s elastic–Debye formulation, which expresses the Debye temperature ($\Theta_D$) in terms of average sound velocity (calculated from longitudinal ($v_l$) and transverse ($v_t$) velocity) as~\cite{ANDERSON1963909},
\begin{subequations}
\label{eq4}
\begin{align}
\Theta_D^{\text{Anderson}} &=
        10^{13}\times\frac{h}{k_B}
        \left( \frac{3\,N_A\,n_a}{4\pi V} \right)^{\!1/3}
        \left[
            \frac{1}{3}
            \left(
                \frac{2}{v_t^3} + \frac{1}{v_l^3}
            \right)
        \right]^{-1/3}\ \mathrm{with}\ v_t = \sqrt{\frac{G_{VRH}}{\rho}}\
\mathrm{\And}\ v_l = \sqrt{\frac{B_{VRH} + 4/3G_{VRH}}{\rho}},
    \label{eq4_a} \\[6pt]
    \Theta_D^{\text{Anderson}} &=
        10^{13}\times\frac{h}{k_B} 
        \left(\frac{3}{4\pi}\right)^{\!1/3} \left(\frac{1}{V_{\mathrm{atom}}}\right)^{\!1/3}
         \left(\frac{1}{\rho}\right)^{1/2}
        \left[ \frac{1}{3}\left(         2\,G_{\mathrm{VRH}}^{-3/2}
            +
            \left(B_{\mathrm{VRH}} + \tfrac{4}{3}G_{\mathrm{VRH}}\right)^{\!-3/2}\right)
        \right]^{-1/3},
    \label{eq4_b}
\end{align}
\end{subequations}
where $h/k_B = 4.7992\times 10^{-11}$ K\,s, $n_a = 6.022\times10^{23}$ mol$^{-1}$ is Avogadro's number, $N_A$ is the number of atoms per formula unit, $V$ is molar volume, $V/n_aN_A=V_{\rm atom}$ is the volume per atom (\AA$^3$/atom), $\rho$ is the mass density (g/cm$^{3}$), and $G_{\rm VRH}$, $B_{\rm VRH}$ (GPa) are the Voigt--Reuss--Hill shear and bulk moduli, respectively. The prefactor $10^{13}$ arises because we use the same units as in the MP/AFLOW database, enabling a direct comparison with \autoref{eq3}. A term-by-term comparison reveals that the SISSO-predicted equation can be rephrased as, 
\begin{equation}
\label{eq5}
\boxed{\;\displaystyle
\Theta_D^{\mathrm{SISSO}}
= 10^{13}\times\frac{h}{k_B}
\left(\frac{3}{4\pi}\right)^{1/3}
\left(\frac{1}{V_{\mathrm{atom}}}\right)^{1/3}
\left(\frac{1}{\rho}\right)^{1/2}
\left[
\frac{1}{2}
\left(\frac{G_{\mathrm{VRH}} + E}{E^{1/2}}\right)
\right]
- 0.691.
\;\vphantom{\rule{8pt}{18pt}}\;}
\end{equation}
Interestingly, while Anderson's model expresses the mean sound velocity in terms of bulk (and shear) modulus, SISSO predicts an equivalent formula in terms of Young's (and shear) modulus, which is more commonly measured in experiments than the bulk modulus. Comparing predictions from the Anderson model and the SISSO formula, we find remarkable agreement [Section S5 and Figure S3, SI]. This agreement demonstrates that the PLS–SISSO framework can extract compact, physically meaningful scaling relations from high-dimensional materials data, recovering the established elastic description of \(\Theta_D\) in an interpretable form.

\subsubsection{Validating SISSO Expression Across Real Materials}

\begin{figure*}
\centering
\fbox{\includegraphics[width=0.95\linewidth]{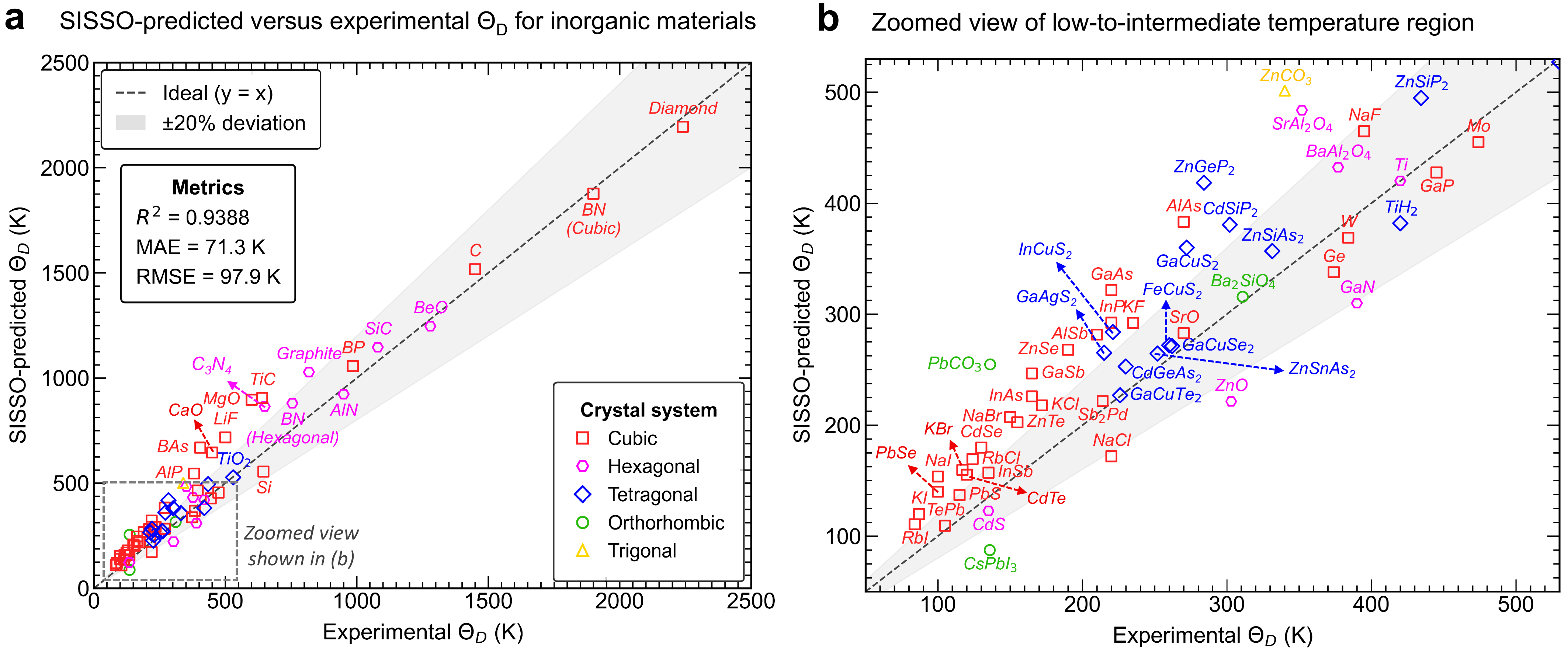}}
\caption{\justifying\footnotesize {Experimental validation of interpretable ML predictions.} Parity plots comparing $\Theta_D^{SISSO}$ [\autoref{eq3}] against experimental values. {(a)} Full range plot (0--2500~K) demonstrating the broad predictive capability of the model. {(b)} Zoomed view of 50–530~K range. The dashed line represents ideal agreement ($\Theta_D^{SISSO}$ = $\Theta_D^{\text{Exp}}$), and the shaded region denotes the $\pm$20\% deviation envelope. The dataset includes ionic rock salt compounds (NaCl, MgO, CaO, SrO, PbS, PbSe, PbTe), covalent diamond, graphite, zinc blende, and semiconductors (Si, Ge, GaP, GaAs, and III--V/II--VI families), super-hard ceramics (cubic and hexagonal BN, AlN, SiC, BeO), wurtzite structures (ZnO, CdS), hexagonal structures (BaAl$_2$O$_4$, SrAl$_2$O$_4$), chalcopyrites (CuGaS$_2$, ZnSiP$_2$, CdGeAs$_2$), the half-Heusler compound PdSb$_2$, and the soft halide perovskite CsPbI$_3$. Experimental Debye temperatures with their literature sources and Materials Project entry IDs are provided in the Supporting Information in Ref.~\cite{Pathak2025PISR}.} 
\label{fig:4}
\end{figure*}

Experimental Debye temperatures ($\Theta_D^{\text{Exp}}$) are compiled from ten independent studies~\cite{Abrahams_10.1063/1.431443, Slack_10.1063/1.321373, Bohmhammel_2210650220, Specific_heat_CuGaSe2, Jacob_PhysRevB.35.8, Morelli2006, Denault10.1021, Gamsjaeger2018, YOSHIASA2021126327, van_doi:10.1021/acs.jpcc.3c05846}, covering 71 inorganic compounds across different crystal systems (\autoref{fig:4}). Collectively, these materials span a wide range of Debye temperatures ($\Theta_D^{\text{Exp}}$) from $\sim$84 K (RbI) to $\sim$2240 K (diamond). The dataset integrates values derived from complementary experimental techniques---including X-ray and neutron diffraction, Raman spectroscopy, low-temperature calorimetry of specific heat, macroscopic elastic constant measurements, and nuclear-resonance photon-scattering spectroscopy (NRPS)---each selectively sensitive to different regions of the phonon spectrum, thereby providing a cross-validated and physically heterogeneous benchmark for $\Theta_D$ determination. 

We obtain $\Theta_D^{\text{SISSO}}$ from \autoref{eq3} using Materials Project DFT data, resulting in $R^2 \approx 0.94$ with MAE = 71.3 K and RMSE = 97.9 K (\autoref{fig:4}), indicating consistent performance across a broad benchmark set. Residual deviations between experiment and $\Theta_D^{\text{SISSO}}$ arise from several physical factors, most notably the absence of finite-temperature anharmonic renormalization in DFT-derived elastic constants, as most Materials Project elastic-constant data are computed at 0~K. Additional deviations arise from significantly low-energy optical-phonon contributions, particularly in lead chalcogenides, CsPbI$_3$, and heavy alkali halides. This is an intrinsic limitation of the Debye model, which accounts for only acoustic phonon branches. 

Experimental uncertainty also contributes to deviations, with technique- and setup-dependent scatter arising from variations in sample purity, stoichiometry, and fitting protocols across calorimetry, diffraction, Raman, and NRPS measurements. Despite these factors, the model reproduces $\Theta_D^{\text{Exp}}$ within $\pm$20\% for the majority of compounds, from soft perovskites to ultra-hard covalent solids. This agreement shows that the Debye temperature across chemically diverse materials is primarily controlled by acoustic phonons, with higher-order phonon effects providing only secondary corrections, thereby validating the elastic constant, atomic packing, and density-derived SISSO scaling law (\autoref{eq3}) as a broadly transferable predictive framework.

\subsection{Critical Regime Analysis for Practical Design Guidelines}
\label{3.2}
\begin{figure*}
\centering
\fbox{\includegraphics[width=1\linewidth]{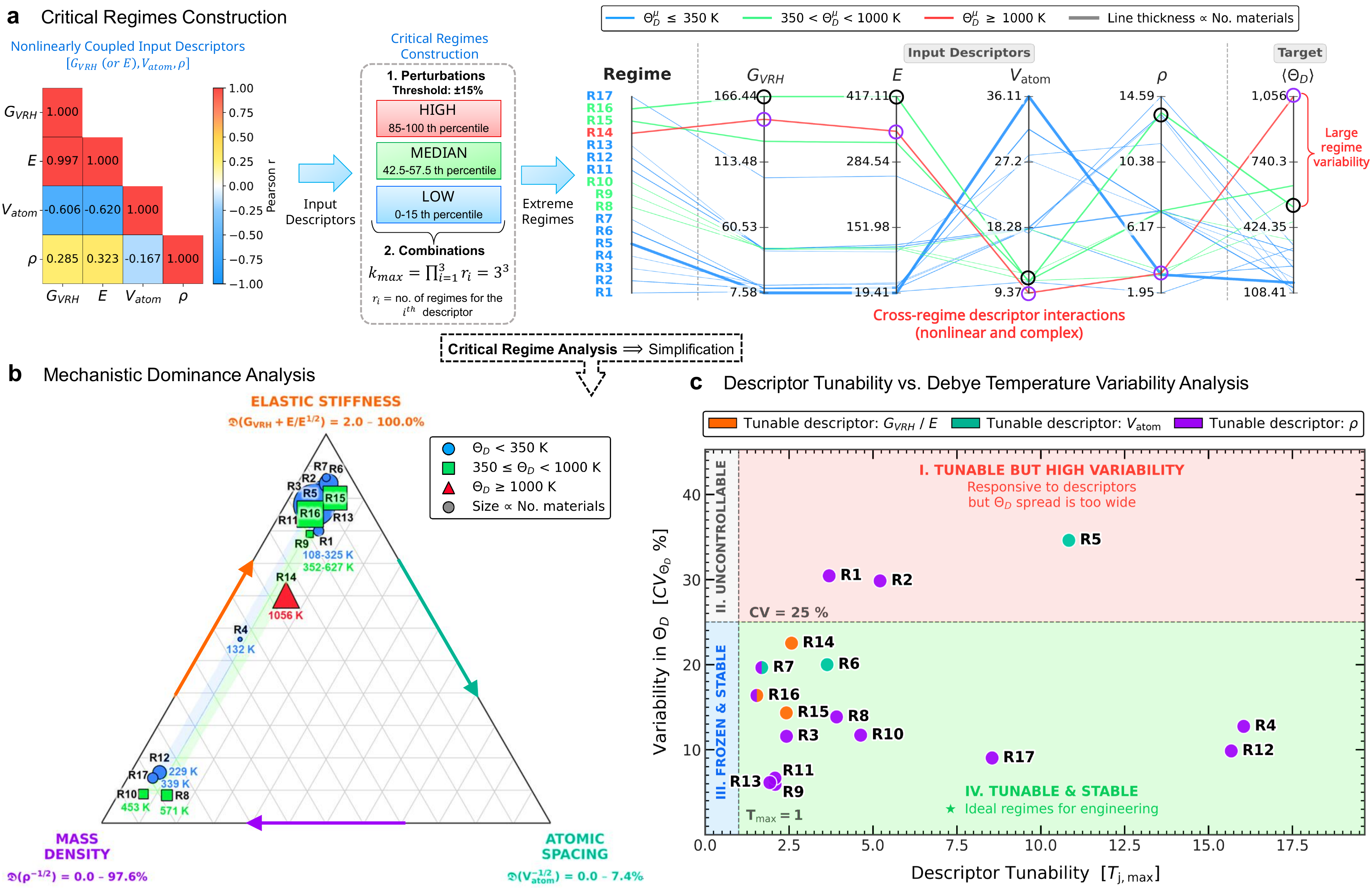}}
\caption{\justifying\footnotesize {Critical Regime Analysis for Debye temperature.} {(a)}~Critical regime construction. Pearson correlation confirms that $G_\mathrm{VRH}$ (or $E$), $V_\mathrm{atom}$, and $\rho$ are largely independent. Each descriptor is partitioned into LOW, MEDIAN, and HIGH quantiles; one-at-a-time perturbations yield 27 combinations, of which 17 are statistically robust. These regimes are linked in the parallel-coordinate plot, connecting input descriptors to the mean $\Theta_D$. Each vertical axis represents the regime-wise mean of a given property, and colored lines denote $\Theta_D$ ranges. Black and purple circles indicate R16 and R14, respectively. {(b)}~Mechanistic dominance analysis. A ternary map quantifies the relative contributions of elastic stiffness, density, and atomic spacing to $\Theta_D$ variability within each regime; symbol color encodes $\Theta_D$ range and symbol size the number of materials. Two dominant clusters near the elastic-stiffness and mass-density vertices identify the primary mechanistic drivers. {(c)}~Descriptor tunability analysis. Descriptor tunability ($T_\mathrm{max}$) is plotted against the coefficient of variation (CV) of $\Theta_D$; symbol color denotes the dominant tunable descriptor. Mass density controls tunability in most regimes; elastic moduli control tunability of the high-$\Theta_D$ regime (R14), while density and atomic volume control tunability of the low-$\Theta_D$ regime (R7).}
\label{fig:5}
\end{figure*}

The SISSO-derived scaling for Debye temperature (\autoref{eq3}) implies that $\Theta_D$ is maximized in elastically stiff, structurally compact, and light materials. These descriptors are intrinsically coupled through inter-atomic bonding, atomic packing, atomic mass, and related factors. Their nonlinear interplay confines the accessible materials space and may give rise to narrow regions or ``critical~regimes'', where small perturbations in descriptor values produce large variations in $\Theta_D$. Identifying these regimes reveals the most effective ways to perform targeted modifications to elastic stiffness, density, or atomic structure to tune $\Theta_D$, thereby guiding materials design. To ensure reliable regime statistics in the sparsely populated extremes of descriptor space, the following analysis is carried out on the combined Materials Project and AFLOW dataset.

Pearson correlation analysis [\autoref{fig:5}(a)] shows that $G_\mathrm{VRH}$ and $E$ are nearly perfectly correlated ($r = 0.997$), while $V_\mathrm{atom}$ moderately anti-correlates with elastic moduli ($r \approx -0.6$), reflecting the tendency of stiff materials to be compact. Although density and atomic volume are physically linked via $\rho = m_\mathrm{atom}/V_\mathrm{atom}$ (where $m_\mathrm{atom}$ is the mean atomic mass), wide variation in $m_\mathrm{atom}$ across chemistries results in their weak linear correlation ($r \approx -0.2$). Since $G_\mathrm{VRH}$ and $E$ co-vary continuously and monotonically, they are treated as a single coupled descriptor with shared levels. Variance inflation factors (VIFs) confirm this: including both moduli yields extreme multicollinearity (VIFs reach 287 for $G_\mathrm{VRH}$ and 303 for $E$, with 1.77 for $V_\mathrm{atom}$ and 1.62 for $\rho$), whereas treating them as a single descriptor drops VIFs to 1.67 ($G_\mathrm{VRH}/E$), 1.58 ($V_\mathrm{atom}$), and 1.09 ($\rho$), well below the suggested threshold of 3--5~\cite{hair2019multivariate}, leaving no statistically redundant descriptors.

Each descriptor is then partitioned into three quantiles---LOW ($\leq15^{th}$) percentile, MEDIAN (42.5--57.5$^{th}$ percentile), and HIGH ($\geq85^{th}$ percentile)---to isolate extreme and central behaviors while retaining sufficient sample size per regime. We subsequently apply controlled one-at-a-time perturbations across these quantiles for each independent descriptor~\cite{Morris01051991}. Given their strong linear correlation and monotonic co-variation, $E$ and $G_\mathrm{VRH}$ are perturbed jointly. Of the resulting $3^3 = 27$ combinations, we retain 17 regimes for further analysis [\autoref{tab:1}].

The parallel-coordinate map [\autoref{fig:5}(a)] immediately reveals a non-trivial interaction between input descriptors, and the resulting $\Theta_D$. For example, regimes R14 and R16 have the highest elastic moduli in the dataset, yet R14 yields the highest mean $\Theta_D$, while R16 yields substantially lower values, despite having a higher mean elastic modulus than R14. This demonstrates that stiffness alone cannot determine $\Theta_D$, and motivates a systematic decomposition of regime-dependent contributions through critical regime analysis (CRA). The CRA proceeds in two steps: (i)~a dominance analysis identifying which descriptor controls each regime, and (ii)~a tunability analysis determining which descriptor can be varied with a predictable effect on $\Theta_D$.

\subsubsection{Dominance Analysis}
To quantify mechanistic dominance, the SISSO-derived terms $\{\Phi_j\}$ and $\Theta_D$ are standardized, and a joint linear regression on the standardized terms yields regression coefficients $\beta^{*}_j$, where $|\beta^{*}_j|$ measures the sensitivity of $\Theta_D$ to unit variation in $\Phi_j$. This sensitivity is combined with the incremental coefficient of determination $\Delta R^2_j= R^2_{\text{all}} - R^2_{\text{all}-\Phi_j}$, quantifying the unique predictive contribution of each term as the performance loss when $\Phi_j$ is excluded, and the remaining terms are refitted, analogous to Budescu's dominance analysis~\cite{Budescu1993}. These two metrics are integrated into a normalized dominance index,
\begin{equation}
    \mathfrak{D}_j =
    \frac{|\beta^{*}_j| \cdot {\Delta R^2_j}}
         {\sum_m |\beta^{*}_m| \cdot 
         {\Delta R^2_m}}
    \times 100\%,
    \label{eq:dominance}
\end{equation}
where $\mathfrak{D}_j$ represents the relative predictable-contribution of term $\Phi_j$ to the variability of $\Theta_D$ in a regime, the summation runs over all SISSO terms. 

The ternary map [\autoref{fig:5}(b)] plots these dominance fractions, with vertices representing SISSO-derived terms for elastic stiffness $(G_\mathrm{VRH}+E)/E^{1/2}$, mass density $\rho^{-1/2}$, and atomic spacing $V_\mathrm{atom}^{-1/3}$. Most regimes cluster near the elastic-stiffness vertex ($\mathfrak{D}_{G_\mathrm{VRH}/E} = 82.5$--$99.9\%$), confirming bond stiffness as the primary driver. A secondary cluster forms near the density vertex (R8, R10, R12, R17; $\mathfrak{D}_{\rho} = 90$--$97.6\%$), revealing density as a primary factor in specific regimes. Among them, there are two low-density regimes (R8, R10), where reduced lattice inertia facilitates faster phonon propagation, which partially offsets reduced elastic stiffness, yielding $\Theta_D$ up to 866~K. In the remaining two high-density regimes (R12, R17), elevated vibrational inertia suppresses the speed of sound despite high stiffness, lowering $\Theta_D$.

Two regimes deviate notably from the rest of the clusters [\autoref{fig:5}(b)], as they have sizeable contributions from all the descriptors. For example, R14 has contributions from elastic stiffness ($\mathfrak{D}_{G_\mathrm{VRH}/E} = 63.8\%$), density ($\mathfrak{D}_{\rho} = 28.8\%$), and atomic spacing ($\mathfrak{D}_{V_\mathrm{atom}} = 7.4\%$), and produces the highest $\Theta_D$ values through the simultaneous presence of strong bonding, low mass density, and compact packing. On the other hand, R4 exhibits the opposite combination---weak stiffness, elevated density, and moderate atomic spacing---yielding low $\Theta_D$ values. 

\begin{table}
\caption{Statistical summary of the 17 descriptor-based regimes for Debye temperature. The most critical regimes, in which a common term dictates both dominance and tunability, are highlighted in bold. See Tables~S3 and S4, SI for LOW/MID/HIGH ranges and the remaining regime-specific data.}
\label{tab:1}
\centering
\scriptsize
\begin{tabular}{cccccccccc}
\toprule
\multirow{2}{*}{\textbf{Regime}} & 
\multirow{2}{*}{\textbf{Count}} & 
\multirow{2}{*}{\textbf{$\mathbf{G_{VRH}}$}} & 
\multirow{2}{*}{\textbf{$\mathbf{E}$}} & 
\multirow{2}{*}{\textbf{$\mathbf{V_{atom}}$}} & 
\multirow{2}{*}{\textbf{$\mathbf{\rho}$}} & 
\multicolumn{4}{c}{\textbf{Debye Temperature Statistics [K]}} \\
\cmidrule(lr){7-10}
& & & & & & \textbf{Min} & \textbf{Max} & \textbf{Mean $\pm$ Std} & \textbf{CV (\%)} \\
\midrule

R1  & 34  & LOW  & LOW  & LOW  & LOW  & 117.21 & 527.45 & $324.89 \pm 98.87$   & 30.43 \\
R2  & 44  & LOW  & LOW  & MID  & LOW  & 74.44  & 354.06 & $238.34 \pm 71.13$   & 29.84 \\
R3  & 11  & LOW  & LOW  & MID  & MID  & 147.71 & 224.97 & $180.38 \pm 20.89$   & 11.58 \\
\textbf{R4}  & \textbf{8}   & \textbf{LOW}  & \textbf{LOW}  & \textbf{MID}  & \textbf{HIGH} & \textbf{100.03} & \textbf{155.95} & \textbf{131.94 $\pm$ 16.82}   & \textbf{12.75} \\
R5  & 318 & LOW  & LOW  & HIGH & LOW  & 33.26  & 358.20 & $158.24 \pm 54.77$   & 34.61 \\
R6  & 88  & LOW  & LOW  & HIGH & MID  & 65.25  & 179.02 & $132.78 \pm 26.56$   & 20.00 \\
R7  & 23  & LOW  & LOW  & HIGH & HIGH & 64.01  & 134.21 & $108.41 \pm 21.29$   & 19.64 \\
\textbf{R8}  & \textbf{37}  & \textbf{MID}  & \textbf{MID}  & \textbf{LOW}  & \textbf{LOW}  & \textbf{465.96} & \textbf{865.72} & \textbf{571.42 $\pm$ 79.24}   & \textbf{13.87} \\
R9  & 19  & MID  & MID  & LOW  & MID  & 324.60 & 408.16 & $361.65 \pm 21.46$   & 5.93  \\
\textbf{R10} & \textbf{30}  & \textbf{MID}  & \textbf{MID}  & \textbf{MID}  & \textbf{LOW}  & \textbf{380.02} & \textbf{596.87} & \textbf{452.93 $\pm$ 53.03}   & \textbf{11.71} \\
R11 & 57  & MID  & MID  & MID  & MID  & 264.84 & 362.94 & $310.66 \pm 20.71$   & 6.67  \\
\textbf{R12} & \textbf{53}  & \textbf{MID}  & \textbf{MID}  & \textbf{MID}  & \textbf{HIGH} & \textbf{176.01} & \textbf{264.72} & \textbf{229.48 $\pm$ 22.60}   & \textbf{9.85}  \\
R13 & 7   & MID  & MID  & HIGH & MID  & 246.07 & 289.61 & $263.36 \pm 16.20$   & 6.15  \\
\textbf{R14} & \textbf{156} & \textbf{HIGH} & \textbf{HIGH} & \textbf{LOW}  & \textbf{LOW}  & \textbf{693.82} & \textbf{2144.93} & \textbf{1056.24 $\pm$ 237.91} & \textbf{22.52} \\
\textbf{R15} & \textbf{130} & \textbf{HIGH} & \textbf{HIGH} & \textbf{LOW}  & \textbf{MID}  & \textbf{473.93} & \textbf{904.93} & \textbf{626.69 $\pm$ 89.89}   & \textbf{14.34} \\
\textbf{R16} & \textbf{152} & \textbf{HIGH} & \textbf{HIGH} & \textbf{LOW}  & \textbf{HIGH} & \textbf{364.07} & \textbf{736.78} & \textbf{522.92 $\pm$ 85.60}   & \textbf{16.37} \\
\textbf{R17} & \textbf{35}  & \textbf{HIGH} & \textbf{HIGH} & \textbf{MID}  & \textbf{HIGH} & \textbf{280.00} & \textbf{389.96} & \textbf{338.90 $\pm$ 30.60}   & \textbf{9.03}  \\
\bottomrule
\end{tabular}
\end{table}
\subsubsection{Tunability Analysis}
Dominance analysis does not address whether this dominance translates into practical, actionable design control. Therefore, a tunability analysis is performed to identify descriptors that enable controllable, predictable engineering of $\Theta_D$. To quantify regime-specific variability in $\Theta_D$, the coefficient of variation [$CV_{\Theta_D}=\sigma_{(\Theta_D)}/\mu_{(\Theta_D)}$] is employed as a standard statistical measure. Descriptor tunability within each regime is evaluated using a normalized descriptor-based tunability index ($T_j$),
\begin{equation}
\label{eq:tunability}
T_j=\frac{\Delta D_j^{\text{norm}}}{\Delta P_{\text{eff}}^{\text{norm}}}, \quad
\Delta D_j^{\text{norm}}=\frac{D_{(j,\max)}-D_{(j,\min)}}{D_{(j,\text{global},\max)}-D_{(j,\text{global},\min)}}, \quad
\Delta P_{\text{eff}}^{\text{norm}}=\frac{1}{N_D}\sum_{i\neq j}\frac{D_{(i,\max)}-D_{(i,\min)}}{D_{(i,\text{global},\max)}-D_{(i,\text{global},\min)}}.
\end{equation}
Here, $N_D$ denotes the number of perturbing descriptors, $D_j$ is the descriptor of interest, $D_i$ are the remaining descriptors, and subscripts ``max/min'' and ``global'' denote regime-local and dataset-wide extrema, respectively. The term $\Delta P_{\text{eff}}^{\text{norm}}$ represents the average normalized variation of all descriptors except $D_j$ and serves as a baseline. A descriptor is considered tunable when the ratio $T_j>1$; $T_j\approx1$ indicates proportional variation, $0<T_j<1$ limited variation, and $T_j\approx0$ a nearly inactive (frozen) descriptor. A tunable descriptor ($T_j > 1$) can be varied independently to explore design options. The maximum tunability index, $T_{\mathrm{j,max}}$ (maximum of $T_j$), is connected to the variation in Debye temperature ($CV_{\Theta_D}$) across all 17 regimes, as illustrated in \autoref{fig:5}(c). Marker colors denote the descriptor(s) that are meaningfully tunable ($T_j > 1$). Regimes with multiple tunable descriptors are represented by multi-colored markers. 

A regime with high tunability and low CV implies $\Theta_D$ does not change much despite a large variation of a given descriptor. As shown in \autoref{fig:5}(c), most regimes lie in the Tunable \& Stable quadrant ($T_j > 1$ and $\mathrm{CV} < 25\%$), where tunable descriptors provide reliable control over $\Theta_D$. Mass density is the primary tunable descriptor across this quadrant, while elastic moduli (atomic volume) are highly tunable only in R14, R15, and R16 (R6 and R7). Upper-right quadrant ($T_j > 1$ and $\mathrm{CV} > 25\%$) includes the lowest-$\Theta_D$ regimes (R1, R2, and R5), with $\mathrm{CV} \approx 30$–35\%. The absence of regimes in the lower-left and upper-left quadrants indicates that every regime contains at least one term with $T_j>1$, confirming that the selected descriptors capture the majority of the tunable behavior of $\Theta_D$ across the dataset.

The highest tunable regimes (R4, R12, and R17) exhibit low Debye temperatures ($\Theta_D < 350$~K) with low variability ($\mathrm{CV} \approx 9.0-12.8\%$). In these regimes, $\Theta_D$ can be substantially tuned through density adjustments alone ($T_\rho\approx8.6-16.1$), while elastic moduli and atomic volume have limited variations ($T < 0.4$). Similarly, R8 and R10 are also tunable via density ($T_\rho\approx 3.9-4.6$ and $\mathrm{CV} \approx 11.7-13.9\%$). Dominance analysis [\autoref{fig:5}(b)] also reveals density to be the dominant controlling factor for all these regimes. Among other regimes in the Tunable \& Stable quadrant, R14, R15, and R16 ($T_{G_{VRH}/E}\approx 1.5-2.6$ and $\mathrm{CV} \approx 14.3-22.5\%$) have elastic stiffness as the primary feature, both in terms of dominance and tunability. 

Several other regimes in the Tunable \& Stable quadrant, such as R3, R7, R9, R11, and R13 ($T_\rho\approx1.7-2.4$ and $\mathrm{CV} \approx 6-20\%$), are tunable via density, although elastic stiffness is the dominant controlling factor for all of them [\autoref{fig:5}(b)]. Two of the regimes, R6 and R7 ($T_{V_{atom}}\approx1.1-3.6$ and $\mathrm{CV} \approx 20\%$), are tunable via atomic volume, yet elastic stiffness is again the dominant controlling factor for both of them [\autoref{fig:5}(b)]. In these regimes, such apparent tunability offers limited practical design leverage, as variations in these descriptors do not exert dominant control over the variability of $\Theta_D$. Among all the regimes, R7 and R16 are tunable by more than one descriptor.

Upper-right quadrant (Tunable but High Variability) includes the low-$\Theta_D$ regimes, R1, R2 (density being the primary tunable feature), and R5 (atomic volume to be the primary tunable feature). Despite reasonably high tunability, particularly for R5 ($T_{V_{atom}}\approx11$), a high $\mathrm{CV} \approx 30$–35\% implies less control over resultant $\Theta_D$. Note that the high CV is not due to a lack of data availability in these regimes, as R5 has the largest number of materials among all regimes shown in \autoref{tab:1}.

One can use the above analysis for practical design guidelines. For example, high-$\Theta_D$ (R14) is accessible by choosing low density and atomic volume within narrow ranges, as their variations remain effectively frozen ($T \sim 0.1$), while the third parameter, elastic moduli, can be tuned over a high-value range [\autoref{tab:1}]. On the other hand, one can tune the density (R4, R12, R17) or volume (R6, R7) to design low-$\Theta_D$ materials. Maintaining a $\mathrm{CV} < 25\%$ ensures controlled pathways for designing materials with desired properties.

\subsection{Unsupervised Learning: PCA}
\label{3.3}
Principal component analysis (PCA) is used to extract global physical trends in the materials-property space. Guided by partial least squares regression (PLS), the analysis focuses on the descriptors most strongly correlated with the Debye temperature--$G_{VRH}$, $E$, $\rho$, and $V_{atom}$. When applied in an unsupervised manner, PCA identifies orthogonal directions that capture the largest intrinsic variance, rather than explicitly maximizing correlation with $\Theta_D$ (see Section~\ref{2.4} for model details). The resulting low-dimensional latent space naturally organizes materials into chemically and structurally related clusters that correlate with distinct $\Theta_D$ scales. 

\begin{figure*}
\centering
\fbox{\includegraphics[width=1\linewidth]{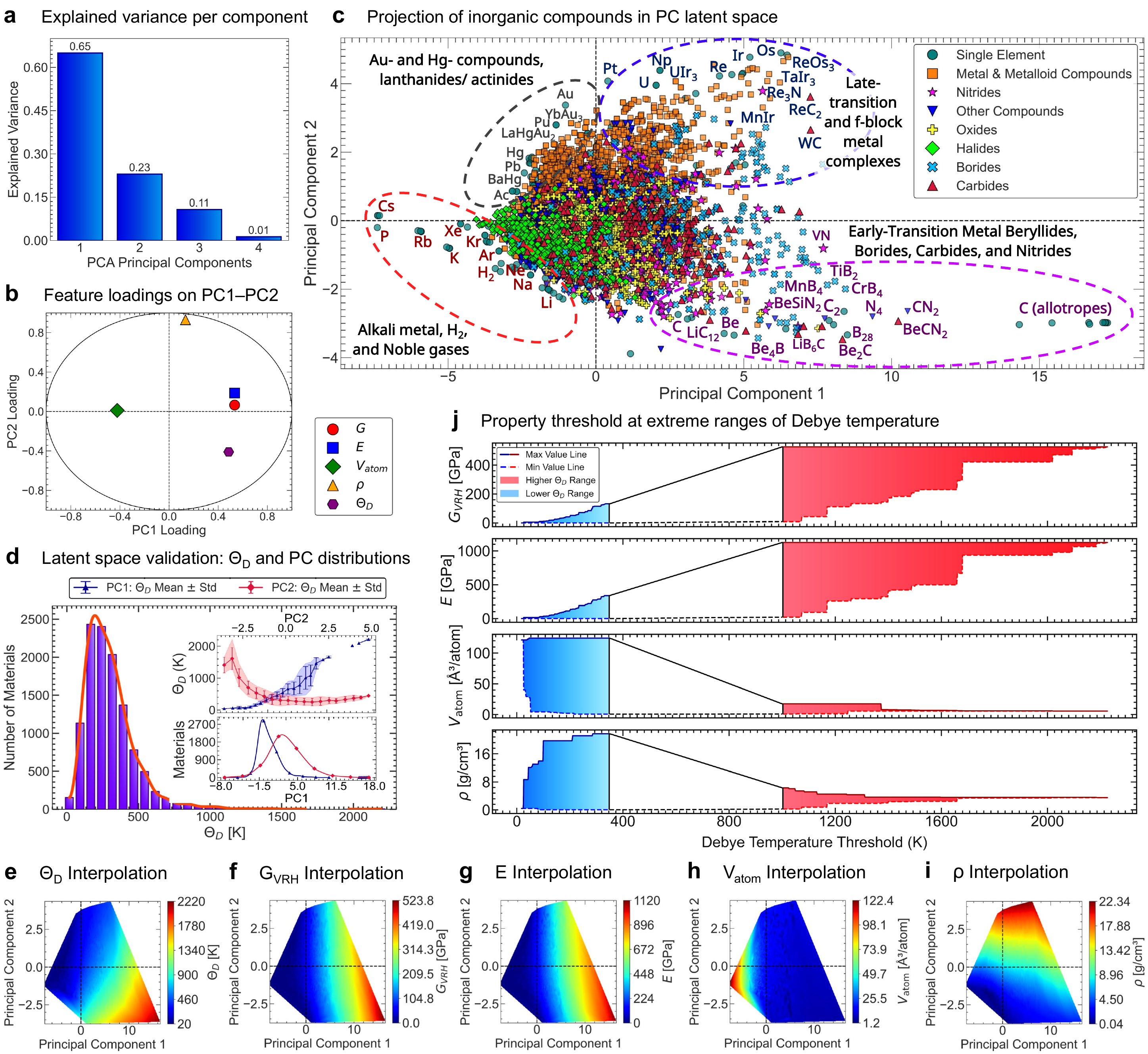}}
        \caption{\footnotesize{Principal component analysis uncovers mechanical and structural trends governing $\Theta_D$ across 11,509 compounds.} {(a)}~The~first two components capture $\sim$88\% of the variance, indicating that dominant physical mechanisms lie within this subspace. {(b)} Loadings for these two components show alignment of $\Theta_D$ with elastic moduli, inverse correlation with atomic volume, and a nonlinear dependence on density. {(c)} Compositional clustering of materials in PC1--PC2 space highlighted by four different ellipses (\textit{an interactive plot is provided with supporting information in Ref.~\normalfont{\cite{Pathak2025PISR}})}. {(d)} Histogram of $\Theta_D$ versus material count with a smoothed overlay, peaking near $\Theta_D \sim 300$~K. Insets show PC1 (blue) and PC2 (red) distributions against material count (bottom) and $\Theta_D$ (top), with PC1 varying in tandem with $\Theta_D$. {(e–i)} Contour plots of interpolated material properties in the PC1–PC2 subspace. {(e)} $\Theta_D$ increases from quadrant II to IV. {(f,g)} Shear and Young's moduli follow similar trends to $\Theta_D$ contours, with minor deviations. {(h)} $V_{atom}$ shows an inverse gradient relative to $\Theta_D$, with alkali compounds and noble gases clustering in large-volume regions. {(i)} $\rho$ peaks in quadrants I--II, corresponding to heavy-metal clusters. The combined contour patterns indicate that high-$\Theta_D$ occurs in closely packed, stiff materials, whereas low-$\Theta_D$ occurs in loosely packed, compliant materials. {(j)} PCA-derived feature thresholds for extreme $\Theta_D$ ranges. The light blue region represents the min–max spread as $\Theta_D$ decreases below 350~K, and shows a monotonic decline in $G_{\text{VRH}}$ and $E$ with increasing $V_\mathrm{atom}$, and $\rho$. The red region captures trends with increasing $\Theta_D$ above 1000~K, where $G_{\mathrm{VRH}}$ and $E$ converge to their maxima, and $V_\mathrm{atom}$ and $\rho$ shift toward narrow ranges of their lower values. These statistically bounded trends provide design heuristics for discovering both low- and high-$\Theta_D$ materials.}
    \label{fig:6}
\end{figure*}

\subsubsection{Latent Space Organization and Compositional Clustering}

The explained-variance spectrum in \autoref{fig:6}(a) shows that PC1 (65\%) and PC2 (23\%) together capture approximately 88\% of the total variance, indicating that the coupled elastic, structural, and vibrational behavior can be represented within a two-dimensional latent space with minimal information loss. The loading plot [\autoref{fig:6}(b)] reveals the relationships between features and principal components: $\Theta_D$ and the elastic moduli ($G_{VRH}$ and $E$) project strongly and positively onto PC1, identifying elastic stiffness as the dominant driver of high vibrational energy scales. In contrast, $V_{atom}$ loads in the opposite direction to $\Theta_D$, while $\rho$ occupies an intermediate position.

All 11,509 materials are projected onto the PC1--PC2 latent space using their respective loading weights [\autoref{fig:6}(c)]. The latent space is dominated by metal--metal systems (6,582 entries), followed by oxides (1,128) and halides (684), with smaller contributions from nitrides (535), carbides (462), borides (412), elemental allotropes (293), and other compounds (1,413). This broad compositional distribution enables direct comparison of how distinct bonding chemistries are organized within a common low-dimensional physical landscape. A dense concentration of materials is observed near the origin of the PC1--PC2 plane, consisting primarily of metal--metal compounds, halides, and oxides, with smaller contributions from carbides, nitrides, and other classes. Beyond this central population, four well-defined clusters emerge.

The first cluster (red ellipse) lies at negative PC1 and PC2 and is dominated by alkali metals and their compounds, including metal--metal systems with alkali and alkaline-earth elements, as well as halides and noble-gas solids. Notably, the elemental members of this group align along an approximately linear trajectory, with atomic number decreasing from the upper left to the lower right of the latent space, indicating a systematic chemical trend encoded by the principal components.

The second cluster (blue ellipse) occupies the quadrant with positive PC1 and PC2 and is dominated by heavy transition-metal and $f$-block systems, including Ta, Hf, W, Re, Os, Ir, Pt, Tc, Pb, U, and Np, as well as their intermetallic compounds. This region encompasses diverse chemistry, including metal--metal systems (for example, Ir$_3$Rh, TcOs$_3$, ReOs, MoIr$_3$, and CrIr$_3$), nitrides (Re$_3$N, Tc$_3$N, MgTa$_2$N$_3$), carbides (WC, Re$_2$C, Cr$_2$Ir$_2$C), and borides (BOs, Co(BW)$_3$, ReB$_2$, HfB$_2$).

The third cluster (purple ellipse) occupies the region of positive PC1 and negative PC2 and consists predominantly of light, stiff, and strongly covalent materials, including carbides, borides, beryllium-based compounds, and selected nitrides and silicides. Carbon and its allotropes attain the largest PC1 values, followed by CN$_2$, with a clear separation along the PC1 axis; subsequent members include BeCN$_2$, Be$_2$C, and B$_{28}$. The cluster further comprises a broad range of borides, carbides, nitrides, and silicides involving Li and early 3$d$ transition metals, such as CrB$_4$, TiB$_2$, LiB$_6$C, MnB$_4$, TiC, V$_6$C$_5$, VN, LiC$_{12}$, and CrSi$_2$. Compounds formed from light elements (B, Be, C, and N) consistently occupy the highest PC1 values, underscoring the role of strong covalent bonding, combined with low atomic mass, in shaping the latent-space organization. This region also includes oxides such as BeO and BeAl$_2$O$_4$, which maintain high stiffness despite partial ionic character.

The fourth cluster (grey ellipse) occupies the quadrant of negative PC1 and positive PC2 and is characterized by very heavy-element systems. It is dominated by compounds of Au, Hg, Tl, Pb, and Bi, combined with lanthanides and actinides, forming a distinct group of dense, high–atomic-number materials. Representative species include intermetallics such as Au-, Pb, and Hg-based alloys with La, Ac, Pu, (e.g., LaHgAu$_2$, AcTlHg$_2$, Au$_2$Yb, Pb$_2$Pd$_2$Tb$_4$, TlBiTe$_2$, etc.) and related elements.

\figref{fig:6}(d) presents the histogram of $\Theta_D$ (purple bars) together with a smoothed density profile (orange curve). The distribution is left-skewed, with most materials concentrated in the range $\Theta_D \approx 250$--$400$~K and a pronounced maximum near $\Theta_D \approx 300$~K (>2000 entries). Materials with very low ($\Theta_D < 200$~K) or very high ($\Theta_D > 1000$~K) values are comparatively rare. Notably, a pronounced depletion occurs in the interval $\Theta_D \approx 1600$--$2000$~K, suggesting that materials with intermediate vibrational stiffness in this range are intrinsically rare or thermodynamically less favorable.

The lower inset of \autoref{fig:6}(d) shows the distributions of PC1 (blue) and PC2 (red) as a function of the number of materials. The PC1 distribution closely mirrors that of $\Theta_D$, with most materials concentrated at intermediate values and a pronounced gap in the range PC1 $\approx 11$--$15$, consistent with the depletion observed for $\Theta_D \approx 1600$--$2000$~K. In contrast, the PC2 distribution is more centrally peaked and approximately symmetric about zero, with a broader spread and no discernible gap. The upper inset of \autoref{fig:6}(d) shows the dependence of PC1 and PC2 on $\Theta_D$. At both low and high $\Theta_D$, the PC1 values remain tightly bound, exhibiting minimal spread across the dataset, whereas PC2 spans a substantially wider range and displays stronger fluctuations, particularly at the extremes of $\Theta_D$. These trends demonstrate that PC1 encodes the dominant physical mechanisms governing $\Theta_D$, while PC2 primarily adds variability within the latent space.

\subsubsection{Physical Interpretation and Property Trends}

To elucidate the physical origin of the clustering, contour maps are drawn to visualize property variations across the latent space [\autoref{fig:6}(e--i)]. Debye temperature increases diagonally from low $\Theta_D$ alkali-metal--dominated region ($-$PC1, PC2 $\approx 0$), toward the high $\Theta_D$ B--Be--C--N–rich region [\autoref{fig:6}(e)]. Together with \autoref{fig:6}(c), this trend indicates that compounds containing B, Be, C, N, and Si systematically occupy the high-$\Theta_D$ ranges, while materials enriched in alkali and alkaline-earth elements populate the low-$\Theta_D$ direction of the latent space. The contour maps for $G_{VRH}$ [\autoref{fig:6}(f)] and $E$ [\autoref{fig:6}(g)] show similar gradients across the latent space, with high stiffness concentrated in the first and fourth quadrants ($\sim 400$--$500$~GPa for $G_{VRH}$ and $\sim 700$--$1100$~GPa for $E$). In contrast, $\Theta_D$ [\autoref{fig:6}(e)] attains its maximum only in the fourth quadrant, indicating that large elastic stiffness is necessary but not sufficient for high $\Theta_D$. This observation is consistent with the Debye theory: $\omega_D \sim \sqrt{k_{\text{bond}}/m}$~\cite{Debyehttps://doi.org/10.1002/andp.19123441404}, and $\Theta_D \propto \omega_D$. While high-moduli result in large $k_{\text{bond}}$, a simultaneously heavy $m$ suppresses $\omega_D$, reducing $\Theta_D$. Thus, heavy-metal compounds (first quadrant) exhibit high stiffness yet only moderate $\Theta_D$, whereas lighter transition-metal compounds (fourth quadrant) combine strong bonding with lower mass, resulting in elevated $\Theta_D$.

\figref{fig:6}(h) shows that the atomic volume exhibits contour gradients nearly opposite to those of $\Theta_D$. For a given bond type, $V_{\text{atom}}$ reflects the intrinsic connection between bond strength and atomic packing: stronger bonding corresponds to more ``closely packed'' atoms. This connection becomes apparent from the definition of the Debye temperature, $\Theta_{D} = \frac{\hslash}{k_{B}} k_{D} \, \overline{v}_{m}$, where $k_{D}$ is the Debye wavevector and $\overline{v}_{m}$ is expressed in terms of the effective elastic stiffness and density as $\overline{v}_m\sim\sqrt{C_{\text{eff}}/\rho}$~\cite{GilvarryPhysRev.102.308, ANDERSON1963909}. An expanding atomic volume ($V_{\text{atom}}$) leads to decreased $C_{\text{eff}}$, which reduces $\overline{v}_{m}$ and consequently suppresses $\Theta_D$. The alkali metals, clustered around $(-\mathrm{PC1}, -\mathrm{PC2})$ region, provide a prototypical example. The lattice parameter increases from $0.351$~nm in Li to $0.614$~nm in Cs, while the melting point drops from $453$~K to $302$~K, signaling progressive bond softening with increasing $V_{\text{atom}}$, and a pronounced decrease in $\Theta_D$ from $332.31$~K to $38.74$~K is observed.

While $C_{\text{eff}}$ depends on $V_{\text{atom}}$, the latter has hardly any effect on $\rho$, which is mainly a function of atomic mass. For example, despite increasing $V_{\text{atom}}$, mass density of alkali metals increases from $0.53$~g/cm$^{3}$ in Li to $1.93$~g/cm$^{3}$ in Cs, leading to Debye temperature reduction, as $\Theta_D \propto \rho^{-1/2}$ [\autoref{eq3}]. \figref{fig:6}(i) reveals that high-density materials concentrate in the $(+\mathrm{PC1},+\mathrm{PC2})\ \text{and}\ (-\mathrm{PC1},+\mathrm{PC2})$ quadrant, dominated by heavy-metal compounds. Large atomic mass elevates $\rho$ and depresses phonon frequencies through $\omega_D \sim \sqrt{k_{\rm bond}/m}$, thereby limiting $\Theta_D$. This effect becomes especially pronounced in Au-, Pb-, and Hg-based systems, as well as in lanthanide and actinide compounds, where extremely high densities suppress $\Theta_D$ below 350~K. In contrast, light-element solids such as Be, B, C, and N occupy entirely different ranges, where low atomic mass and strong directional bonding cooperatively drive $\Theta_D$ to extreme values.

The PCA-guided property mapping [\autoref{fig:6}(e--i)] reveals continuous trends between $\Theta_D$ and the four descriptors along well-defined directions in latent space. Leveraging these trends, we apply statistical filtering across 11,509 compounds to partition the dataset by $\Theta_D$ and extract extremal bounds for $G_{\mathrm{VRH}}$, $E$, $V_{\mathrm{atom}}$, and $\rho$. Thresholds are defined on a 2~K grid over $[0, 350]$ K (yielding 6,796 materials) and $[1000, \Theta_D^{\max}]$~K (124 materials, $\sim1\%$ of the dataset), dividing $\Theta_D$ into three regimes: low ($<350$ K), intermediate (350–1000 K), and high ($>1000$ K). The resulting envelopes [Table~S5, SI, and \autoref{fig:6}(j)] reveal convergence toward opposite physical limits in descriptor space.

At low-$\Theta_D$ extreme, elastic stiffness collapses toward small values ($G_{\mathrm{VRH}}\sim0.027$–1.68~GPa and $E\sim0.075$–4.70~GPa near 50~K), while atomic volume has high values (27-124~\AA$^3$/atom) and density varies from low to medium range (0.42-12.1 ~g/cm$^{3}$). Despite their abundance (>6,000 materials), such systems are structurally fragile and exhibit poor mechanical integrity. In contrast, the high-$\Theta_D$ limit emerges only under extreme elastic stiffness ($G_{\mathrm{VRH}}\approx520$–526 GPa, $E\approx1115$–1125 GPa near 2000 K), coupled with structural descriptors in a narrow low range ($V_{\mathrm{atom}}\approx5.5$–5.7 \AA$^3$/atom, $\rho\approx3.5$–3.6 g/cm$^{3}$), consistent with Regime R14 in CRA. Such a combination is very rare, highlighting a materials design challenge in this range.

Remarkably, the PCA analysis reveals that the dimensionality reduction is not merely statistical—it captures the underlying physics: the leading components encode the fundamental interplay of stiffness, atomic mass, and packing density that governs lattice vibrational behavior. This analysis uncovers the underlying structure–property correlations embedded in the latent space, yielding a physically interpretable map of the design space for discovering high-performance materials.

\subsection{Predicting new materials with targeted Debye temperature}
\label{3.4}
\begin{table*}
\footnotesize
\caption{New materials with targeted Debye temperatures discovered via physics-guided OQMD screening. Data are listed in descending order of $\Theta_D$. Reported properties include structural parameters, elastic moduli, Phonopy-calculated ($\Theta_{\mathrm{D}}^{\mathrm{Phonopy}}$) and SISSO-predicted ($\Theta_{\mathrm{D}}^{\mathrm{SISSO}}$) Debye temperatures, and SISSO predicted lattice thermal conductivity ($\kappa_L^{\mathrm{SISSO}}$), specific heat capacity ($c_p^{\mathrm{SISSO}}$), and thermal diffusivity ($\alpha^{\mathrm{SISSO}}$) at 300~K.$^{\dagger}$}
\label{tab:2}
\makebox[\textwidth][c]{%
\begin{tabularx}{1\linewidth}{c c c c c c c c c c c c c}
\toprule
\textbf{Formula} & \textbf{Crystal} & $\mathbf{N_A}$ & $\mathbf{V_\mathrm{atom}}$ & $\mathbf{\rho}$ & $\mathbf{G_\mathrm{VRH}}$ & $\mathbf{B_\mathrm{VRH}}$ & $\mathbf{E}$ & $\Theta_D^{\mathrm{Phonopy}}$ & $\Theta_D^{\mathrm{SISSO}}$ & $\kappa_L^{\mathrm{SISSO}}$ & $c_p^{\mathrm{SISSO}}$ & $\alpha^{\mathrm{SISSO}}$ \\

& \textbf{System} &  & [\AA$^3$/atom] & [g/cm$^3$] & [GPa] & [GPa] & [GPa] & [K] & [K] & [W/mK] & [J/kgK] & [$\times10^{-6}$ m$^2$/s] \\
\midrule

BeB$_{12}$N$_2^*$ & Trigonal & 15 & 7.24 & 2.55 & 204.16 & 240.64 & 477.46 & 1513.01 & 1514.69 & 34.19 & 1551.62 & 8.64 \\
BeB$_{12}$N$_2$ & Triclinic & 15 & 7.14 & 2.59 & 183.77 & 231.38 & 435.91 & 1382.37 & 1437.67 & 29.46 & 1613.52 & 7.06 \\
B$_{13}$CN & Trigonal & 15 & 7.33 & 2.52 & 191.13 & 233.62 & 450.53 & 1372.96 & 1471.73 & 31.50 & 1599.37 & 7.83 \\
BeB$_2$ & Orthorhombic & 6 & 7.69 & 2.21 & 160.02 & 173.24 & 367.05 & 1171.93 & 1407.64 & 49.07 & 1612.04 & 13.79 \\
LiB$_{15}^*$ & Orthorhombic & 32 & 7.77 & 2.26 & 144.03 & 183.34 & 342.42 & 1257.68 & 1324.63 & 13.57 & 1730.09 & 3.47 \\
Be$_{17}$V$_2$ & Trigonal & 19 & 8.41 & 2.65 & 156.25 & 133.88 & 337.47 & 940.69 & 1217.37 & 19.91 & 858.33 & 8.75 \\
TiBeC & Triclinic & 3 & 8.65 & 4.39 & 209.06 & 229.70 & 481.20 & 970.93 & 1096.75 & 79.06 & 749.71 & 24.00 \\
CrN$_2$ & Hexagonal & 6 & 7.80 & 5.68 & 231.87 & 325.86 & 562.26 & 1103.21 & 1062.72 & 50.66 & 722.88 & 12.59 \\
Be$_3$Cr$_2$B & Orthorhombic & 12 & 8.18 & 4.80 & 196.98 & 222.17 & 456.13 & 879.00 & 1038.87 & 27.51 & 724.06 & 7.92 \\
Be$_7$Cr$_4$B & Orthorhombic & 12 & 8.45 & 4.62 & 179.45 & 202.98 & 415.82 & 875.00 & 1000.36 & 24.74 & 735.53 & 7.29 \\
Mn$_2$BeB$_2$ & Tetragonal I & 10 & 7.79 & 5.98 & 216.15 & 285.42 & 517.75 & 885.86 & 997.37 & 31.54 & 665.92 & 7.92 \\
LiBeB & Monoclinic & 6 & 10.47 & 1.42 & 59.22 & 54.43 & 130.37 & 909.39 & 956.72 & 16.05 & 1576.17 & 7.19 \\
MnBe$_2$ & Hexagonal & 12 & 8.35 & 4.83 & 164.15 & 190.04 & 382.37 & 850.33 & 939.36 & 21.42 & 720.93 & 6.15 \\
Si$_3$N$_4$ & Hexagonal & 14 & 10.62 & 3.13 & 119.27 & 234.86 & 306.01 & 1111.80 & 936.84 & 15.58 & 1092.09 & 4.55 \\
Ti$_6$Be$_{23}^*$ & Cubic & 29 & 9.74 & 2.91 & 98.51 & 129.82 & 235.86 & 878.20 & 896.53 & 7.54 & 1130.00 & 2.30 \\
Ti$_3$C$_2$N & Trigonal & 6 & 10.01 & 5.02 & 170.27 & 265.66 & 420.89 & 811.90 & 894.58 & 35.24 & 685.90 & 10.23 \\
Ti$_6$C$_5$ & Monoclinic & 11 & 11.18 & 4.69 & 160.12 & 213.22 & 384.20 & 801.66 & 859.98 & 22.31 & 631.22 & 7.54 \\
Ti$_6$C$_4$N & Monoclinic & 11 & 11.05 & 4.77 & 159.58 & 216.13 & 384.19 & 806.63 & 854.95 & 22.01 & 630.87 & 7.31 \\
Li$_4$BeN$_2$ & Trigonal & 7 & 9.45 & 1.63 & 47.06 & 69.38 & 115.15 & 803.26 & 840.61 & 9.81 & 2177.03 & 2.77 \\
Li$_4$C$_3$ & Monoclinic & 7 & 9.93 & 1.52 & 41.38 & 61.16 & 101.29 & 803.75 & 800.95 & 8.50 & 2235.08 & 2.49 \\
V$_8$CN$_3$ & Monoclinic & 12 & 10.56 & 6.05 & 147.32 & 267.85 & 373.48 & 697.09 & 748.74 & 16.50 & 561.93 & 4.85 \\
BeV$_3$N & Orthorhombic & 10 & 10.49 & 5.53 & 128.46 & 216.48 & 321.74 & 699.50 & 730.75 & 16.22 & 604.07 & 4.85 \\
Cr$_2$N & Trigonal & 9 & 9.61 & 6.79 & 139.37 & 292.08 & 360.74 & 634.82 & 712.21 & 17.61 & 553.38 & 4.72 \\
Mn$_2$Be & Tetragonal I & 3 & 9.66 & 6.80 & 137.45 & 222.51 & 341.95 & 632.90 & 699.78 & 36.15 & 531.32 & 10.01 \\
Cr$_{23}$C$_6$ & Cubic & 29 & 10.05 & 7.23 & 136.46 & 300.47 & 355.56 & 572.37 & 674.29 & 7.38 & 502.24 & 2.03 \\
Mn$_8$CN$_3$ & Triclinic & 12 & 9.20 & 7.43 & 124.68 & 308.98 & 329.70 & 606.48 & 656.98 & 11.82 & 532.93 & 2.99 \\
\bottomrule
\end{tabularx}%
}
\begin{tablenotes}\footnotesize
  \item \textbf{\textit{Note:}} [*]~Dynamically unstable compounds. $[{\dagger}]$ Complete DFT-derived elastic, structural, and temperature-dependent thermodynamic properties, including full elastic tensors, Poisson's ratio, sound velocities, Vickers hardness, heat capacity [$C_v(T)$], entropy [$S(T)$], and free energy [$F(T)$] for all 25 compounds are provided in the supplementary data spreadsheet in Ref.~\cite{Pathak2025PISR}.
\end{tablenotes}
\end{table*}

Building on the mechanistic insights from CRA and the global descriptor trends revealed by PCA, we next translate these relationships to derive design rules governing the extreme limits of $\Theta_D$.\\ 
\textit{Step 1--Governing descriptors:} 
PLS analysis identifies four descriptors---$G_{\mathrm{VRH}}$, $E$, $V_{\mathrm{atom}}$, and $\rho$---as sufficient to capture the dominant trends underlying $\Theta_D$.\\ 
\textit{Step 2--Scaling law:} 
A SISSO-derived scaling relation (\autoref{eq3}) establishes that $\Theta_D$ increases (decreases) with $G_{\mathrm{VRH}}$ and $E$ ($V_{\mathrm{atom}}$ and $\rho$), thereby defining the pathways to obtain high- or low-$\Theta_D$ limits.\\
\textit{Step 3--Feature dominance:} 
Dominance analysis reveals that the high-$\Theta_D$ limit (R14) arises from substantial contributions of all four descriptors. In contrast, the mid- and low-$\Theta_D$ limit is governed by either density (R12, R17), elastic moduli (R1, R2, R3, R5, R6, R7, R11, R13), or a balanced contribution of both (R4).\\
\textit{Step 4--Tunability at extremes:} Tunability analysis reveals that the high-$\Theta_D$ limit (R14) is uniquely tunable by elastic moduli, with $V_{\mathrm{atom}}$ and $\rho$ confined to narrow ranges. Conversely, the low-$\Theta_D$ limit (R6, R7) is tunable via $V_{\mathrm{atom}}$ and $\rho$, while elastic moduli are restricted within a limited range.\\
\textit{Step 5--Chemistries at extremes:} 
PCA shows that the high-$\Theta_D$ limit is dominated by compounds of light elements (B, Be, C, N, Si), their combinations with early 3$d$-transition metals (Ti, V, Cr, Mn), and Li-based systems, having low atomic mass and strong bonding. In contrast, the low-$\Theta_D$ regime is dominated by alkali and alkaline-earth metal-based compounds, as well as heavy-metal systems (e.g., Au/Hg-containing compounds, lanthanides, actinides), having high atomic mass and weak bonding.\\ 
\textit{Step 6--Quantitative design limits:} 
For the low $\Theta_D$ limit, the design space is broad, with some constraints on stiffness: $G_{\mathrm{VRH}}$ and $E$ span low to medium values. For the high-$\Theta_D$ limit, space collapses into a narrow envelope: $G_{\mathrm{VRH}} \approx 520$–526~GPa, $E \approx 1116$–1125~GPa, $V_{\mathrm{atom}} \approx 5.64$–5.66~\AA$^3$/atom, and $\rho \approx 3.53$–3.54~g/cm$^3$ near 2200 K, highlighting the intrinsic rarity of this regime. The precise descriptor bounds for each $\Theta_D$ threshold interval are reported in Table S5, SI. 
\begin{figure*}
\centering
\fbox{\includegraphics[width=1\linewidth]{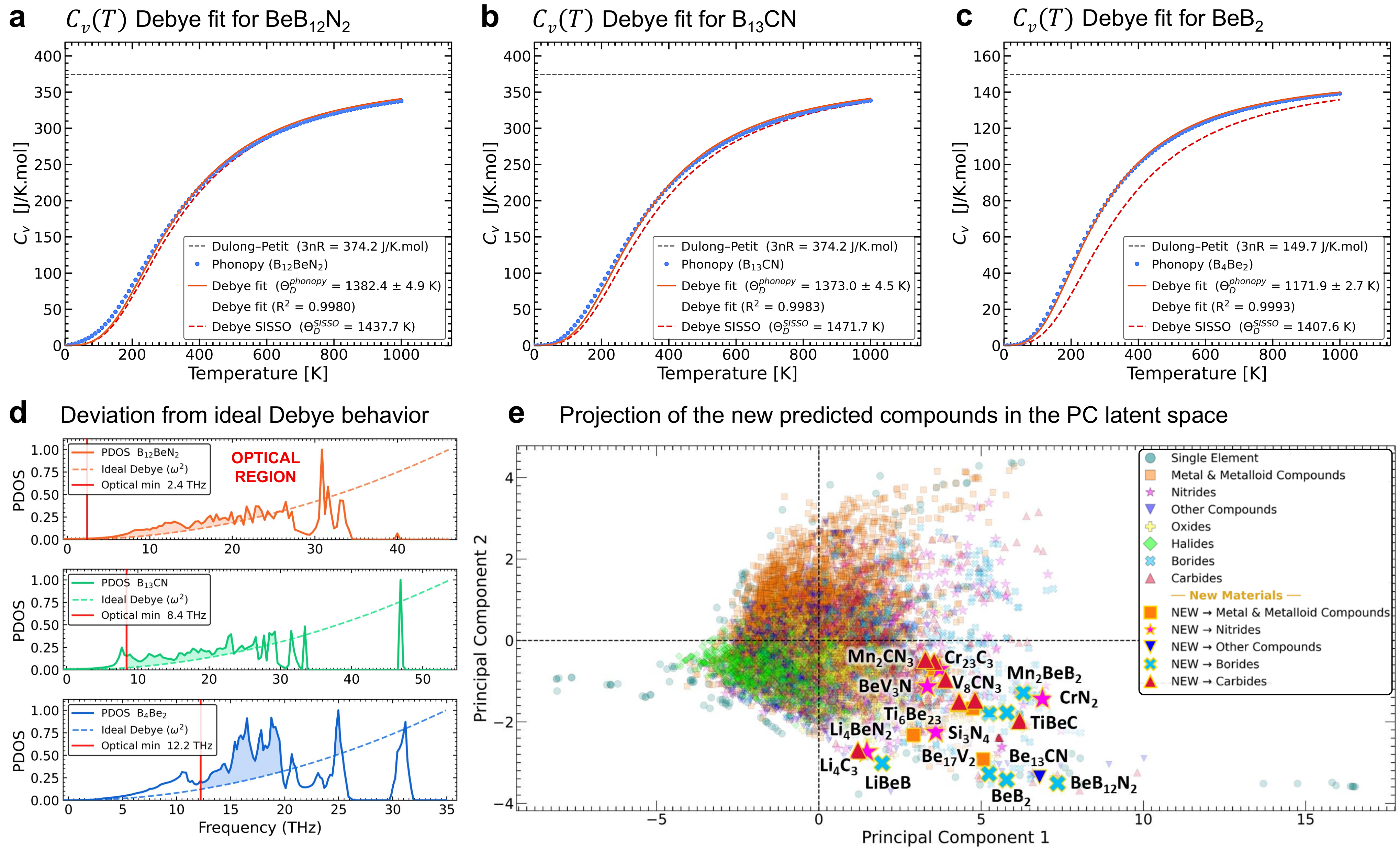}}
\caption{\justifying\footnotesize {First-principle validation and characterization of new predicted compounds.} Temperature-dependent isochoric heat capacity, $C_v(T)$, for {(a)}~BeB$_{12}$N$_2$ (triclinic phase), {(b)}~B$_{13}$CN, and {(c)}~BeB$_2$, obtained from \textit{ab initio} phonon DOS (blue markers), fitted to the Debye model over 5--1000~K (orange line), and reconstructed from SISSO-derived $\Theta_D$ (red dashed line). BeB$_{12}$N$_2$ and B$_{13}$CN show close agreement between Phonopy and SISSO predictions ($\sim4\% - 7\%$), while BeB$_2$ exhibits larger deviations ($\sim$20\%). {(d)} Normalized phonon DOS, $g(\omega)$, compared with the Debye spectrum ($\propto \omega^2$); the vertical line marks the minimum optical phonon frequency. BeB$_{12}$N$_2$ and B$_{13}$CN remain largely Debye-like, whereas BeB$_2$ shows significant low-frequency optical-mode weight (12--25~THz). {(e)} Projection of predicted compounds (large symbols, color-coded by chemical family) onto the PCA latent space of the 11,509-material dataset (small symbols). The candidates cluster in the high-$\Theta_D$ region (+PC1/$-$PC2), with BeB$_{12}$N$_2$ and B$_{13}$CN occupying the most extreme positions, consistent with their ultrahigh $\Theta_D$ values and validating the predictive fidelity of the descriptor-based design rules.}
    \label{fig:7}
\end{figure*}

Guided by the above strategy, we conduct a targeted screening of previously uncharacterized multicomponent systems within the chemistries identified by Step 5, using Open Quantum Materials Database~\cite{OQMDSaal2013}. Convex-hull analysis of DFT-calculated formation energies from the OQMD ternary phase diagrams identifies 25 compounds [Figure~S4, SI] on the hull ($\Delta E_{\mathrm{hull}} = 0$) with $\Delta H_f^{\mathrm{atom}} < 0$, confirming thermodynamic stability~\cite{OQMDKirklin2015}. The mechanical stability of the identified compounds is further assessed using the DFT-derived stiffness tensor (see Section~\ref{2.4} for technical details),  used to verify the Born mechanical stability criteria~\cite{Born_1940}; all 25 compounds satisfy these conditions. Phonon dispersion calculations using Phonopy~\cite{phonopy-phono3py-JPSJ} further confirm the dynamical stability of 23 out of 25 compounds, exhibiting no imaginary (negative) frequencies across the Brillouin zone, which would otherwise indicate lattice instabilities associated with structural distortions or soft modes. The remaining two of the three compounds (LiB$_{15}$, Ti$_6$Be$_{23}$) show imaginary phonon modes at multiple Brillouin-zone points and are classified as dynamically unstable at 0~K [Figures~S5(e) and S6(g), SI].

A notable case is BeB$_{12}$N$_2$, whose high-symmetry $R\bar{3}m$ structure exhibits a doubly degenerate imaginary phonon mode at $\Gamma$, corresponding to a negative frequency of $-8.9$~THz [Figure~S5(a), SI], indicative of a saddle point on the potential energy surface. Structural relaxation along the frozen-phonon soft-mode eigenvector using Phonopy’s frozen-phonon scheme~\cite{TOGO20151, Togo_2023} yields a lower-symmetry triclinic ground state, 292~meV lower in energy, which is fully dynamically stable. This triclinic phase is retained as the true ground-state structure in all subsequent analyses. Detailed phonon dispersions for the remaining compounds are provided in Section S9, SI.

The Debye temperature of each stable compound is first estimated using the SISSO scaling relation, yielding $\Theta_D^{\mathrm{SISSO}}$ (\autoref{eq3}) based on DFT-derived $G_{\mathrm{VRH}}$, $E$, $V_{\mathrm{atom}}$, and $\rho$, and subsequently refined by fitting the Phonopy-computed $C_v(T)$ to the Debye model (\autoref{eq2}) over the temperature range 5–1000~K to obtain $\Theta_D^{\mathrm{Phonopy}}$. The two estimates are in broad agreement (\autoref{tab:2}), with $\Theta_D^{\mathrm{SISSO}}$ generally overestimating $\Theta_D^{\mathrm{Phonopy}}$ by 0.1–29\%. This offset arises because the SISSO relation is anchored to elastic moduli and thus implicitly assumes a purely acoustic Debye continuum limit with a quadratic phonon density of states (PDOS) $g(\omega) \propto \omega^2$, valid only in the long-wavelength limit~\cite{ToherPhysRevB.90.174107}. In contrast, the full \textit{ab initio} $g(\omega)$ deviates from this idealization through non-negligible optical-branch contributions across the Brillouin zone, and the total heat capacity is obtained by integrating over the complete $g(\omega)$~\cite{FULTZ2010247}. When these optical modes are present, particularly at low and intermediate frequencies, they redistribute vibrational spectral weight away from the ideal Debye form and enhance $C_v$ at intermediate temperatures. When fitted within the Debye framework (\autoref{eq2}), this excess low- and intermediate-frequency spectral weight effectively softens the vibrational spectrum, leading to a reduced $\Theta_D^{\mathrm{Phonopy}}$ relative to the elastic estimate~\cite{phonopy-phono3py-JPSJ}. 

This effect is directly visible in \autoref{fig:7}(a--d): the $C_v(T)$ curves of BeB$_{12}$N$_2$ and B$_{13}$CN, whose PDOS closely follows the $\omega^2$ trend at low to intermediate optical frequencies [\autoref{fig:7}(d)], and show excellent agreement between Phonopy and SISSO predictions (within $\sim$4--7\%). In contrast, BeB$_2$ exhibits pronounced excess spectral weight in the low-frequency optical band (12--25~THz) [\autoref{fig:7}(d)], which accelerates the rise of $C_v(T)$ at intermediate temperatures and reduces the fitted $\Theta_D^{\mathrm{Phonopy}}$ by $\sim$20\% relative to the SISSO estimate. The remaining compounds follow the same trend, with the magnitude of deviation correlating with the degree of optical-mode contribution in their PDOS [see Figures S5--S11, SI]. Among these 23 dynamically stable compounds, 18 fall within the critical regime R14 ($\Theta_D^{\mathrm{SISSO}} > 690$~K); a nearly 12\% augmentation of the materials database in the high-$\Theta_D$ regime. Projection of the predicted compounds into the PCA latent space [\autoref{fig:7}(e)] shows clustering exclusively in the positive-PC1/negative-PC2 quadrant, thereby validating the predictive fidelity of the framework. \secref{4} discusses the functional mapping of these compounds.

\subsection{Predicting Other Thermodynamic and Transport Properties}
\label{3.5}
Building on the PLS + SISSO framework, we derive compact analytical expressions for heat capacity and lattice thermal conductivity. The models primarily employ descriptors related to crystal structure and elastic response, without explicitly including $\Theta_D$, thermal expansion, or the Gr\"uneisen parameter. Despite their unconventional form, the resulting expressions remain compact and highly accurate, demonstrating SISSO’s ability to uncover nontrivial physical relationships from a limited set of descriptors and underscoring its utility for interpretable predictive modeling. 

\subsubsection{Room Temperature Specific Heat}
According to the Debye model, temperature-dependent specific heat at constant volume ($C_v$) is given by~\cite{Debyehttps://doi.org/10.1002/andp.19123441404},
\begin{equation}
\label{eq2}
C_v = 9 n_a N_A k_B \left( \frac{T}{\Theta_D} \right)^3 \int_0^{\Theta_D / T} \frac{x^4 e^x}{(e^x - 1)^2} \, dx,
\end{equation}
where $n_a$ is the Avogadro number, \( N_A \) is the number of atoms in the formula unit, $k_B$ is the Boltzmann constant, and \( T \) is the absolute temperature (in K). At low temperatures ($T \ll \Theta_D$), only low-frequency phonon modes are thermally populated, and quantum effects dominate, leading to $C_v \approx \frac{12 \pi^4}{5} n_a N_A k_B \left( \frac{T}{\Theta_D} \right)^3$. The classical Dulong-Petit limit is recovered at high-temperature (\( T \gg \Theta_D \)), yielding $C_v \approx 3 n_a N_A k_B$. By recasting lattice vibrations as collective excitations, the Debye model successfully captures the characteristic low-temperature scaling ($C_v \propto T^3$) and remains a cornerstone in the theoretical description of solids.

Experimentally, however, $C_p$ is more accessible than $C_v$~\cite{Hothar2024}. The two are related through the Nernst--Lindemann relation refined by Dove~\cite{dove1993introduction},
\begin{equation}
C_p = C_v + \frac{T V \alpha^2}{K_T} = C_v + \alpha^2 B_{\mathrm{VRH}} V T,
\label{eq6}
\end{equation}
where $V$ is the unit-cell volume, $K_T$ the isothermal compressibility, $\alpha$ the volumetric thermal expansion coefficient, and $B_{\mathrm{VRH}}$ the Voigt--Reuss--Hill bulk modulus. The additional term $\alpha^2 B_{\mathrm{VRH}} V T$ represents the anharmonic contribution associated with thermal expansion. For materials with small $\alpha$ at 300~K—such as most metals and densely packed solids—this term is negligible, yielding $C_p \approx C_v$, which explains the near-unity correlation between $C_p$ and $C_v$ observed in Figure~S1,~SI.

PLS latent component analysis identifies two statistically relevant components explaining 95.3\% of the variance in $C_p$ (PLS1: 87.4\%, PLS2: 7.9\%), isolating five dominant descriptors at 300~K : $N_A$, $\nu$, $G/B$, $V_\mathrm{atom}$, and $G_{\mathrm{VRH}}$. Using these descriptors, SISSO yields a highly accurate closed-form relation with $R^2 = 0.99$ [Figures~S12(a-b), SI],

\setlength{\abovedisplayskip}{3pt}
\setlength{\belowdisplayskip}{3pt}
\begin{equation}
\boxed{\;\displaystyle
\mathrm{C}_p^{\mathrm{SISSO}}
= 3.761 \times N_A \cdot \nu \cdot V_\mathrm{atom}^{1/6}
\cdot e^{G/B} + 0.143
\;\vphantom{\rule{8pt}{12pt}}\;}
\label{eq7a}
\end{equation}
Here, $V_{\rm atom}$ is in \AA$^3$/atom, $M$ is molar mass in kg/mol, and $\mathrm{C}_p^{\mathrm{SISSO}}$ is in $k_B$/cell, which can be converted to J/kg$\cdot$K using $c_{p} = \frac{\mathrm{C}_p^{\mathrm{SISSO}} \times k_B \times n_a}{M}$. The structure of \autoref{eq7a} reflects distinct physical contributions, with $N_A$ encoding the total vibrational degrees of freedom ($3N_A$ phonon modes) that set the leading contribution to the heat capacity. Since $\Theta_D > 300$ K for many materials in the database, not all phonon modes are thermally accessible at room temperature. The remaining terms in \autoref{eq7a} modulate $C_p$ through elastic properties ($\nu$, $G/B$) and atomic packing ($V_\mathrm{atom}$), which together govern the accessible phonon spectrum. From \autoref{eq2} and \autoref{eq6}, the molar specific heat at 300~K [$C_{p,\mathrm{mol}} = \mathrm{C}_p^{\mathrm{SISSO}} \times k_B \times n_a$ (in J/mol$\cdot$K)], can be written in terms of harmonic and anharmonic descriptors as $9n_aN_Ak_B \cdot \Phi$, where $\Phi = \Phi_{\rm harm}\!\left(300/\Theta_D\right) + \Phi_{\rm anharm}\!\left[\alpha, B_{\mathrm{VRH}}, V,N_A, 300\right]$. SISSO identifies the descriptor combination $\left(\nu \cdot V_{\rm atom}^{1/6} \cdot e^{G/B}\right)$ as an effective approximation to this complex non-linear function [see Section S12 and Figure S13, SI].

\subsubsection{Lattice thermal conductivity}
At low temperatures ($T < \Theta_D$), $\kappa_{L}$ increases with $T$ as phonon population increases~\cite{Horaihttps://doi.org/10.1029/JB075i005p00978}, whereas for $T \gtrsim \Theta_D$, heat transport is limited by anharmonic phonon--phonon scattering, leading to a decrease with increasing temperature~\cite{SLACK1973321}. A high Debye temperature implies a strong bond and a high sound velocity, generally leading to a high lattice thermal conductivity. This linkage suggests that intrinsic elastic and structural descriptors, which successfully capture $\Theta_D$, can also provide physically grounded estimates of $\kappa_{L}$.

Latent component analysis via PLS regression identifies two dominant PLS components explaining 65.37\% of the variance in $\kappa_{L}$ (PLS1: 54.85\%, PLS2: 10.52\%; with five key descriptors selected---$G_\mathrm{VRH}$, $E$, $N_A$, $N_E$, and $\rho$---as the most informative features. These descriptors are subsequently used in a SISSO symbolic regression model, which demonstrates robust predictive performance across diverse material classes with $R^2$ score of 0.95 [Figures~S12(c-d), SI],
\begin{equation}
\boxed{\;\displaystyle
\kappa_{L}^{\mathrm{SISSO}}
= 0.279\times
\frac{G_\mathrm{VRH}^{4/3}}
{N_A^{2/3}\rho^{1/2}}
- 0.344,
\;\vphantom{\rule{0pt}{19pt}}\;}
\label{eq8}
\end{equation}
where $\kappa_{L}^{\mathrm{SISSO}}$ is in W/m$\cdot$K, $G_{\mathrm{VRH}}$ in GPa, and $\rho$ in g/cm$^{3}$. The strong dependence on the shear modulus, $G_\mathrm{vrh}^{4/3}$, reflects the enhancement of phonon group velocities, resulting in higher heat transport. In contrast, the inverse dependence on $N_A$ and $\rho$ indicates the suppression of thermal transport arising from increased phonon scattering and increased vibrational inertia. Remarkably, \autoref{eq8} provides a physically transparent estimate of $\kappa_{L}^{\mathrm{SISSO}}$ at 300 K, avoiding expensive density-functional perturbation theory calculations and enabling rapid assessment of general trends in thermal transport behavior and preliminary screening for thermal management applications.

\subsection{Assessing the Performance Against State-of-the-Art DNNs}
\label{3.6}
We next benchmark SISSO against a high-capacity model, such as a deep neural network (DNN). Although non-interpretable, the DNN serves as a very good predictive upper bound. For a controlled comparison, it is trained on the AFLOW dataset using the same PLS-reduced feature space as SISSO [see Section~S13,~SI for details]. Despite using multilayer architectures with $10^4$–$10^5$ parameters [Table S6, SI], it showed no meaningful improvement over SISSO in $R^2$, MAE, or maximum error for $\Theta_D$, $C_p$, and $\kappa_L$. For all three properties, the DNN achieved $R^2 > 0.99$ for $\Theta_D$ and $C_p$ (at 300~K), and $R^2 \sim 0.96$ for $\kappa_L$ (at 300~K) [Figures~S14 and S15, SI], and the differences remained within statistical uncertainty across cross-validation folds. This shows that the added complexity of a black-box model offers no predictive advantage over the interpretable expressions, thereby reinforcing SISSO as an effective, stable, and physically grounded modeling framework.

\section{Discussion}
\label{4}
\begin{figure*}
\centering
\fbox{\includegraphics[width=1\linewidth]{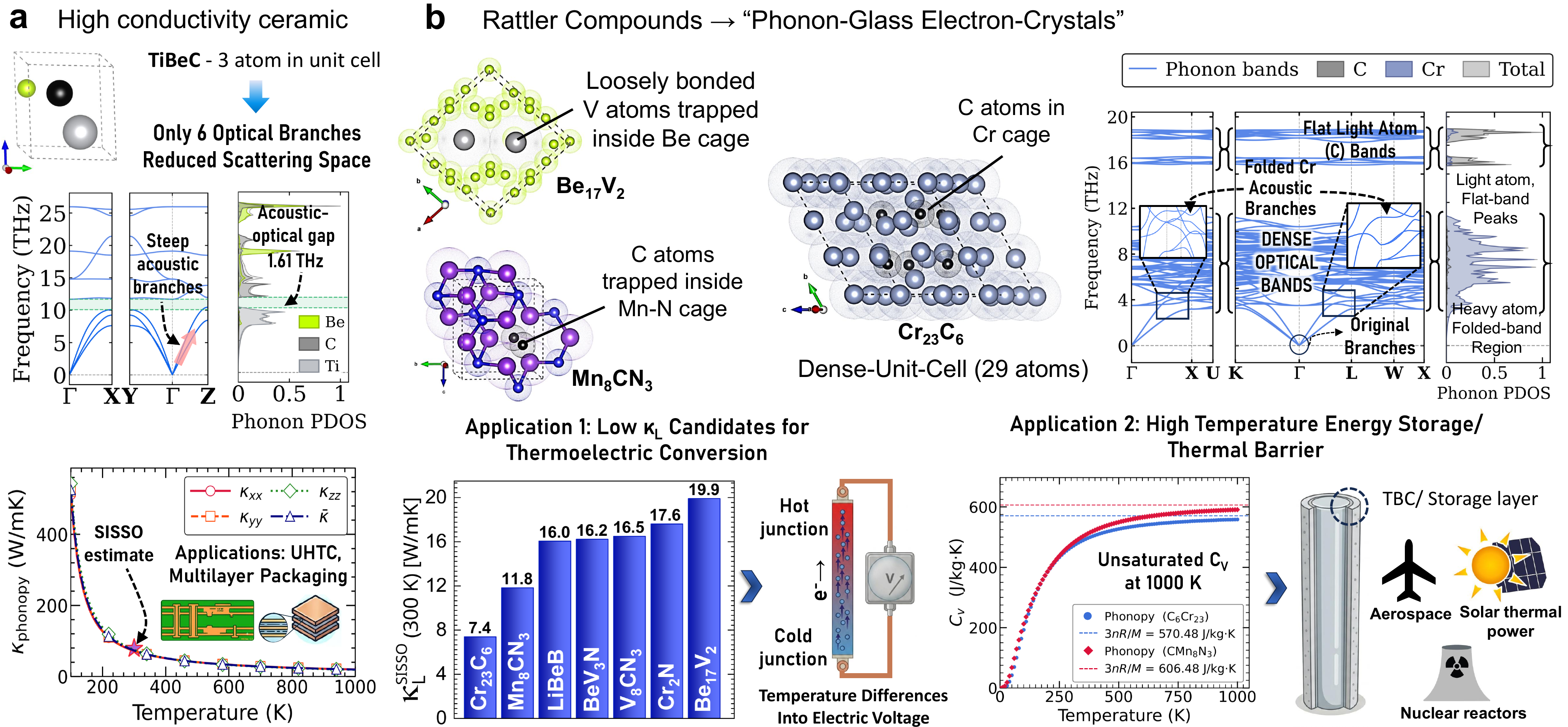}}
\caption{\justifying\footnotesize {Phonon engineering and functional properties of high-$\Theta_D$ compounds.}  {(a)}~TiBeC as a high-thermal-conductivity TM ceramic. Its three-atom primitive cell yields only six optical phonon branches, steep acoustic branches, and a pronounced acoustic-optical gap, leading to reduced phonon scattering and high lattice thermal conductivity, as shown in the phonon dispersion and lattice thermal conductivity profiles. {(b)}~Rattler compounds exhibiting \textit{phonon-glass electron-crystal} behavior, where loosely bonded guest atoms (V in Be$_{17}$V$_2$, C in Mn$_8$CN$_3$, and C in Cr$_{23}$C$_6$) strongly scatter phonons while largely preserving electronic transport. The 7 reported TM ceramics exhibit zero band gap and low $\kappa_L^{\mathrm{SISSO}}$, making them promising for thermoelectric power generation. Furthermore, the high heat capacities of Be$_{17}$V$_2$ and Mn$_8$CN$_3$ highlight their potential for high-temperature thermal energy storage and thermal-barrier applications.}
    \label{fig:8}
\end{figure*}

To map the functional landscape unlocked by our explainable framework, we calculate and systematically characterize the thermophysical and transport properties of the candidate materials residing in the high-$\Theta_D$ regime. This high-$\Theta_D$ domain represents a rare class of materials space where quantum vibrational behavior can persist at high temperatures, giving rise to unconventional phonon-mediated phenomena and materials with diverse technological functionalities. Notably, eight of the newly predicted compounds—BeB$_{12}$N$_2$, B$_{13}$CN, BeB$_2$, Be$_{17}$V$_2$, TiBeC, CrN$_2$, Be$_3$Cr$_2$B, and Be$_7$Cr$_4$B— exhibit ultrahigh-$\Theta_D^{\mathrm{SISSO}} > 1000$~K. These values are beyond the range of most established refractory ceramics, such as TiC, TiN, and AlN ($\Theta_D \sim 1000$~K), and belong to a sparsely populated region occupied by only a handful of benchmark materials, such as BeO, cubic BN, and diamond~\cite{SLACK1973321, PhysRevB.31.2299, KIM201220, Wang_Zhao_2014, PROTIK201731, XU2018722}. While light-element, strongly bonded covalent solids (BeB$_{12}$N$_2$, B$_{13}$CN) are natural candidates for ultrahigh-$\Theta_D$ materials, we also find several early transition-metal (TM) ceramics (Be$_{17}$V$_2$, TiBeC, CrN$_2$, Be$_3$Cr$_2$B, and Be$_7$Cr$_4$B) with $\Theta_D>$ 1000~K due to an intricate balance of low density and extreme lattice stiffness. Li-bearing compounds (like LiBeB, Li$_4$BeN$_2$, and Li$_4$C$_3$) have reduced elastic stiffness; however, their low atomic masses maintain relatively high-$\Theta_D$ and yield very high specific heat capacities ($\sim1600-2200$~J/kgK at 300~K), adding diversity to materials design space.

\figref{fig:8}(a) identifies TiBeC as a high-thermal-conductivity TM ceramic with Phonopy- and SISSO-predicted (\autoref{eq8}) lattice thermal conductivities at 300 K of $\bar{\kappa}_L^{\mathrm{Phonopy}}$ = 73.18 and $\kappa_L^{\mathrm{SISSO}}$ = 79.06~W/mK, higher than those reported for conventional early TM ceramics (20--30~W/mK at 300~K)~\cite{LIANG2021117160, Williams1998}. This elevated conductivity originates from three concurring features in the phonon spectrum: (\textit{i})~the compact 3-atom primitive cell yields 3 acoustic and only 6 optical branches, minimizing phonon scattering phase-space; (\textit{ii})~a large acoustic--optical gap (1.61~THz) suppresses acoustic--optical phonon coupling; and (\textit{iii})~steep acoustic modes near $\Gamma$, with average and maximum group velocities of 4,429 and 9,512~m/s, respectively promotes rapid phonon transport. Combined with high elastic stiffness ($B_\mathrm{VRH}=229.7$, $G_\mathrm{VRH}=209.1$, $E=481.2$~GPa), these features produce a large Debye temperature ($\Theta_D\approx1000$~K) and efficient heat transport. Owing to its low density (4.4 g/cm$^{3}$), approximately 3.6$\times$ lower than WC, TiBeC emerges as an attractive lightweight alternative for thermal-conducting ceramic substrates in power electronics, and weight-sensitive structural applications, including ceramic packaging, and ultra-high temperature ceramics (UHTCs) in hypersonic/aerospace applications~\cite{FAHRENHOLTZ201794}. Notably, despite its triclinic symmetry, TiBeC exhibits nearly isotropic thermal conductivity ($\kappa_{L,\mathrm{max}}/\kappa_{L,\mathrm{min}}=1.097$), ensuring uniform heat dissipation across all crystallographic directions. The electronic band structure [Figure~S16(a), SI] further reveals the metallic-ceramic character of TiBeC, which would increase the total thermal conductivity, thereby consolidating TiBeC as a promising heat-dissipation material.

In contrast, Be$_{17}$V$_2$ represents a phonon-engineering extreme at the opposite end of the spectrum, combining the high Debye temperature ($\Theta_{D}^{\mathrm{SISSO}} = 1217$~K) characteristic of UHTCs with low lattice thermal conductivity [\autoref{fig:8}(b)]. Weakly bonded V atoms embedded in the Be-rich framework give rise to localized, rattler-like vibrations~\cite{Nolas1999Skutterudites}, with V-projected optical modes confined below 8~THz [Figure~S5(f), SI]. Low-frequency optical modes enhance acoustic--optical coupling, efficiently disrupting heat-carrying phonons and reducing lattice thermal conductivity ($\kappa_{L}^{\mathrm{SISSO}} = 19.9$~W/mK at 300~K). This simultaneous presence of low thermal conductivity and high-$\Theta_D$ reflects the coexistence of strong phonon anharmonicity and a rigid lattice framework, reminiscent of the phonon-glass electron-crystal (PGEC) paradigm~\cite{Nolas1999Skutterudites}, favorable for thermoelectric energy conversion~\cite{Snyder2008Complex}. Several other materials like Cr$_{23}$C$_6$, Mn$_8$CN$_3$, LiBeB, BeV$_3$N, V$_8$CN$_3$, and Cr$_2$N have low lattice thermal conductivity, ranging from 7.4 to 19.9~W/mK [\autoref{fig:8}(b)], while electronic structure calculations [Figures~S16--S17, SI] show that all these compounds are metallic; a necessary combination for thermoelectric applications. Comparable thermal conductivities are also found in the semiconductors Li$_4$BeN$_2$, Li$_4$C$_3$, and Si$_3$N$_4$ (9.81, 8.50, and 15.58~W/mK, respectively). In Li$_4$BeN$_2$ and Li$_4$C$_3$, reduced lattice thermal conductivity results from low phonon group velocities (low elastic modulus), while strong phonon--phonon scattering due to acoustic-optical overlap suppresses heat transport in Si$_3$N$_4$ [Figure~S6(f), SI]. 

Interestingly, unlike the canonical rattler paradigm, Cr$_{23}$C$_6$ and Mn$_8$CN$_3$ exhibit framework--guest inversion, in which the TM sublattice forms rigid, cage-like networks that confine the lighter C atoms. This inverted topology with a large number of TM atoms generates a dense manifold of low-frequency optical phonons dominated by the heavy-TM sublattice, which hybridize with acoustic branches, flattening the acoustic dispersion and reducing the phonon group velocities [\autoref{fig:8}(b)]. The strongly confined C atoms exhibit localized high-frequency optical modes, resulting in a distinct two-block phonon density of states that separates heavy- and light-atom vibrations [Figure.~S8,~SI]. The frequency gap separating the two phonon manifolds slows the thermal population of the full vibrational spectrum, so the $c_v$ increases continuously up to 1000 K and remains below the Dulong–Petit limits of 570.48 and 606.48 J/kg$\cdot$K for Cr$_{23}$C$_6$ and Mn$_8$CN$_3$, respectively. The corresponding thermal diffusivities [$\alpha = \kappa_{L}^{\mathrm{SISSO}}/(\rho c_p)$] are $2.03 \times 10^{-6}$ and $2.99 \times 10^{-6}$ m$^2$ s$^{-1}$ at 300 K. Both $c_v$ and $\alpha$ fall within the range reported for state-of-the-art ZrO$_2$-based thermal barrier coatings~\cite{ZHANG201444, YOUNGBLOODTBC1988}, highlighting their potential for thermal barrier and high-temperature energy storage applications~\cite{NitinTBC2002}. Although Li-bearing compounds (Li$_4$BeN$_2$, Li$_4$C$3$), owing to their low atomic masses, exhibit relatively high specific heat capacity compared to Cr$_{23}$C$_6$ and Mn$_8$CN$_3$ with similar thermal diffusivities~[\autoref{tab:2}], their TBC applicability is limited by low elastic moduli resulting in poor thermal stability.

The high-$\Theta_D$ compounds also exhibit outstanding mechanical performance, with hardness values spanning the hard to superhard regime. Notably, Be$_{17}$V$_2$ attains a Vickers hardness of $H_v = 42.53$~GPa (Section~M4), exceeding the conventional superhard threshold ($H_v > 40$~GPa)~\cite{Stan10.1116/1.581977}, while maintaining a high Pugh ratio ($G/B = 1.167$). Several other candidates, including TiBeC, Be$_3$Cr$_2$B, BeB$_2$, Be$_7$Cr$_4$B, B$_{13}$CN, MnBe$_2$, and CrN$_2$, exhibit hardness values of $\geq 30$~GPa, surpassing those of conventional hard-coating ceramics such as TiN, TiC, and CrN~\cite{MAYRHOFER20061032}. These compounds also exhibit consistently high Pugh ratios ($G/B > 0.571$), indicating predominantly brittle, ceramic-like behavior favorable for wear-resistant and protective coating applications. Notably, CrN$_2$ exhibits the highest bulk, shear, and Young's moduli among the predicted compounds (\autoref{tab:2}), exceeding those of conventional TM nitrides. Combined with its high Debye temperature ($\Theta_D \approx 1100$~K), these attributes highlight its potential for protective coatings operating under extreme pressure and thermal environments.

\section{Conclusion}
In conclusion, we have developed an interpretable, physics-guided framework for linking readily available material descriptors to the Debye temperature, \(\Theta_D\), and translating this relationship into targeted materials discovery. Across more than 11,000 compounds, PLS analysis identifies shear modulus, Young's modulus, atomic volume, and density as the dominant descriptors of \(\Theta_D\). SISSO then reduces these variables to a compact analytical scaling relation that closely follows the established elastic-Debye description, while CRA and PCA reveal the restricted regions of materials space associated with extreme Debye temperatures. The resulting descriptor-based relation provides a direct and experimentally accessible route for estimating \(\Theta_D\) without explicit phonon calculations. Our analysis further reveals that elastic stiffness is the dominant contributor to \(\Theta_D\) variability, with its statistical contribution reaching 82.5–99.9\% across the identified regimes. 

Applying the resulting design criteria, targeted screening of OQMD identifies 23 dynamically stable compounds with high predicted Debye temperatures, including eight candidates with \(\Theta_D>1000\) K. These compounds span lightweight borides and Be-containing phases to transition-metal carbides and nitrides, demonstrating that extreme vibrational energy scales can arise from different combinations of stiffness, atomic volume, and mass density. First-principles phonon calculations further reveal an important distinction between the vibrational energy scale and thermal transport. For example, TiBeC combines high \(\Theta_D\) with high lattice thermal conductivity (\(\sim 73\)–79 W/mK), whereas Be\(_{17}\)V\(_2\), despite a similarly high \(\Theta_D\), exhibits much lower lattice thermal conductivity (\(\sim20\) W/mK) because of its low-frequency optical modes. Thus, \(\Theta_D\) provides a measure of the characteristic vibrational energy scale but does not, by itself, determine lattice thermal transport; the distribution and coupling of phonon modes remain essential.

Beyond \(\Theta_D\), the same interpretable-learning strategy yields compact descriptions of room-temperature specific heat and lattice thermal conductivity, indicating that the approach can be extended to related lattice-dynamical properties. More broadly, the combination of analytical scaling, descriptor-regime analysis, and latent-space mapping provides a route from large materials datasets to physically motivated design rules and targeted first-principles validation. The resulting framework, therefore, offers a computationally efficient means of narrowing the search space for materials with extreme vibrational and thermal properties while retaining an explicit connection between the predicted behavior and underlying elastic, structural, and phononic characteristics.

\singlespacing
\setlength{\bibsep}{1pt}
\setlength{\itemsep}{1pt}
\setlength{\parskip}{1pt}
\section*{ACKNOWLEDGMENT}
This research used computational resources at PARAM Rudra 20 PF HPC System and PARAM Sanganak at IIT Kanpur, provided by the Centre for Development of Advanced Computing (C-DAC) under the National Supercomputing Mission (NSM), India's flagship initiative jointly steered by the Ministry of Electronics and Information Technology (MeitY) and the Department of Science and Technology (DST). We also thank the ICME National Hub and CC at IIT Kanpur for providing high-performance computing (HPC) resources.

\section*{Data and code availability}
The datasets generated and/or analyzed during this study, including curated source data from the Materials Project and AFLOW repositories, predicted material properties, DFT input and configuration files, and the code used for analysis, are publicly available in the GitHub repository \href{https://github.com/Shaswat-qm-researcher/pisr-phonon-genesis}{pisr-phonon-genesis}~(Ref.~\cite{Pathak2025PISR}).

\section*{Declaration of interests}
The authors declare no competing interests.

\small
\singlespacing
\setlength{\bibsep}{1pt}
\setlength{\itemsep}{1pt}
\setlength{\parskip}{1pt}

\begin{thebibliography}{10}
\expandafter\ifx\csname url\endcsname\relax
  \def\url#1{\texttt{#1}}\fi
\expandafter\ifx\csname urlprefix\endcsname\relax\def\urlprefix{URL }\fi
\expandafter\ifx\csname href\endcsname\relax
  \def\href#1#2{#2} \def\path#1{#1}\fi

\bibitem{Cheng2022}
G.~Cheng, X.-G. Gong, W.-J. Yin,
  \href{https://doi.org/10.1038/s41467-022-29241-4}{Crystal structure
  prediction by combining graph network and optimization algorithm}, Nature
  Communications 13~(1) (2022) 1492.
\newblock \href {https://doi.org/10.1038/s41467-022-29241-4}
  {\path{doi:10.1038/s41467-022-29241-4}}.
\newline\urlprefix\url{https://doi.org/10.1038/s41467-022-29241-4}

\bibitem{AlbertPhysRevB.109.214102}
A.~Linda, M.~F. Akhtar, S.~Pathak, S.~Bhowmick,
  \href{https://link.aps.org/doi/10.1103/PhysRevB.109.214102}{Accelerating the
  prediction of stacking fault energy by combining ab initio calculations and
  machine learning}, Phys. Rev. B 109 (2024) 214102.
\newblock \href {https://doi.org/10.1103/PhysRevB.109.214102}
  {\path{doi:10.1103/PhysRevB.109.214102}}.
\newline\urlprefix\url{https://link.aps.org/doi/10.1103/PhysRevB.109.214102}

\bibitem{10.1021/acsaenm.6c00545}
O.~Ahmad, A.~Krishnan, N.~Kumar, T.~A. Abinandanan, S.~Bhowmick, R.~Mukherjee,
  \href{https://doi.org/10.1021/acsaenm.6c00545}{Bridging phase-field model and
  deep learning for predicting 2d and 3d microstructure evolution in ternary
  alloys}, ACS Applied Engineering Materials 4~(8) (2026) 4173--4188.
\newblock \href {https://doi.org/10.1021/acsaenm.6c00545}
  {\path{doi:10.1021/acsaenm.6c00545}}.
\newline\urlprefix\url{https://doi.org/10.1021/acsaenm.6c00545}

\bibitem{Rem2019}
B.~S. Rem, N.~Käming, M.~Tarnowski, L.~Asteria, N.~Fläschner, C.~Becker,
  K.~Sengstock, C.~Weitenberg,
  \href{https://doi.org/10.1038/s41567-019-0554-0}{Identifying quantum phase
  transitions using artificial neural networks on experimental data}, Nature
  Physics 15~(9) (2019) 917--920.
\newblock \href {https://doi.org/10.1038/s41567-019-0554-0}
  {\path{doi:10.1038/s41567-019-0554-0}}.
\newline\urlprefix\url{https://doi.org/10.1038/s41567-019-0554-0}

\bibitem{Pimachev2021}
A.~K. Pimachev, S.~Neogi,
  \href{https://doi.org/10.1038/s41524-021-00562-0}{First-principles prediction
  of electronic transport in fabricated semiconductor heterostructures via
  physics-aware machine learning}, npj Computational Materials 7~(1) (2021) 93.
\newblock \href {https://doi.org/10.1038/s41524-021-00562-0}
  {\path{doi:10.1038/s41524-021-00562-0}}.
\newline\urlprefix\url{https://doi.org/10.1038/s41524-021-00562-0}

\bibitem{LU2025101900}
Y.-S. Lu, K.~Yamanaka, H.~Ishii, T.-X. Bui, Y.-J. Hsieh, T.-H. Fang,
  \href{https://www.sciencedirect.com/science/article/pii/S2542529325002561}{Deformation
  mechanisms of multiphase alcocufeniti high-entropy alloys revealed by machine
  learning-assisted molecular dynamics}, Materials Today Physics 59 (2025)
  101900.
\newblock \href {https://doi.org/https://doi.org/10.1016/j.mtphys.2025.101900}
  {\path{doi:https://doi.org/10.1016/j.mtphys.2025.101900}}.
\newline\urlprefix\url{https://www.sciencedirect.com/science/article/pii/S2542529325002561}

\bibitem{Pogue2023}
E.~A. Pogue, A.~New, K.~McElroy, N.~Q. Le, M.~J. Pekala, I.~McCue, E.~Gienger,
  J.~Domenico, E.~Hedrick, T.~M. McQueen, B.~Wilfong, C.~D. Piatko, C.~R.
  Ratto, A.~Lennon, C.~Chung, T.~Montalbano, G.~Bassen, C.~D. Stiles,
  \href{https://doi.org/10.1038/s41524-023-01131-3}{Closed-loop superconducting
  materials discovery}, npj Computational Materials 9~(1) (2023) 181.
\newblock \href {https://doi.org/10.1038/s41524-023-01131-3}
  {\path{doi:10.1038/s41524-023-01131-3}}.
\newline\urlprefix\url{https://doi.org/10.1038/s41524-023-01131-3}

\bibitem{Chen2022}
C.~Chen, S.~P. Ong, \href{https://doi.org/10.1038/s43588-022-00349-3}{A
  universal graph deep learning interatomic potential for the periodic table},
  Nature Computational Science 2~(11) (2022) 718--728.
\newblock \href {https://doi.org/10.1038/s43588-022-00349-3}
  {\path{doi:10.1038/s43588-022-00349-3}}.
\newline\urlprefix\url{https://doi.org/10.1038/s43588-022-00349-3}

\bibitem{Krishnan2020}
M.~Krishnan, \href{https://doi.org/10.1007/s13347-019-00372-9}{Against
  interpretability: a critical examination of the interpretability problem in
  machine learning}, Philosophy \& Technology 33~(3) (2020) 487--502.
\newblock \href {https://doi.org/10.1007/s13347-019-00372-9}
  {\path{doi:10.1007/s13347-019-00372-9}}.
\newline\urlprefix\url{https://doi.org/10.1007/s13347-019-00372-9}

\bibitem{10908240}
K.~Kalasampath, K.~N. Spoorthi, S.~Sajeev, S.~S. Kuppa, K.~Ajay,
  A.~Maruthamuthu, A literature review on applications of explainable
  artificial intelligence (xai), IEEE Access 13 (2025) 41111--41140.
\newblock \href {https://doi.org/10.1109/ACCESS.2025.3546681}
  {\path{doi:10.1109/ACCESS.2025.3546681}}.

\bibitem{ALIBAGHERI2026101971}
E.~Alibagheri, M.~Sandoghchi, A.~Seyfi, M.~Khazaei, S.~M. {Vaez Allaei},
  \href{https://www.sciencedirect.com/science/article/pii/S254252932500327X}{A
  physics-informed machine learning framework for unified prediction of
  superconducting transition temperatures}, Materials Today Physics 60 (2026)
  101971.
\newblock \href {https://doi.org/https://doi.org/10.1016/j.mtphys.2025.101971}
  {\path{doi:https://doi.org/10.1016/j.mtphys.2025.101971}}.
\newline\urlprefix\url{https://www.sciencedirect.com/science/article/pii/S254252932500327X}

\bibitem{Dean2023}
J.~Dean, M.~Scheffler, T.~A.~R. Purcell, S.~V. Barabash, R.~Bhowmik,
  T.~Bazhirov, \href{https://doi.org/10.1557/s43578-023-01164-w}{Interpretable
  machine learning for materials design}, Journal of Materials Research 38~(20)
  (2023) 4477--4496.
\newblock \href {https://doi.org/10.1557/s43578-023-01164-w}
  {\path{doi:10.1557/s43578-023-01164-w}}.
\newline\urlprefix\url{https://doi.org/10.1557/s43578-023-01164-w}

\bibitem{ZeraatiPhysRevMaterials.8.033601}
M.~Zeraati, A.~R. Oganov, T.~Fan, S.~F. Solodovnikov,
  \href{https://link.aps.org/doi/10.1103/PhysRevMaterials.8.033601}{Searching
  for low thermal conductivity materials for thermal barrier coatings: A
  theoretical approach}, Phys. Rev. Mater. 8 (2024) 033601.
\newblock \href {https://doi.org/10.1103/PhysRevMaterials.8.033601}
  {\path{doi:10.1103/PhysRevMaterials.8.033601}}.
\newline\urlprefix\url{https://link.aps.org/doi/10.1103/PhysRevMaterials.8.033601}

\bibitem{PAN202020032}
Y.~Pan, W.~Guan,
  \href{https://www.sciencedirect.com/science/article/pii/S0360319920317353}{The
  hydrogenation mechanism of ptal and iral thermal barrier coatings from
  first-principles investigations}, International Journal of Hydrogen Energy
  45~(38) (2020) 20032--20041.
\newblock \href
  {https://doi.org/https://doi.org/10.1016/j.ijhydene.2020.04.290}
  {\path{doi:https://doi.org/10.1016/j.ijhydene.2020.04.290}}.
\newline\urlprefix\url{https://www.sciencedirect.com/science/article/pii/S0360319920317353}

\bibitem{LyeoPhysRevB.73.144301}
H.-K. Lyeo, D.~G. Cahill,
  \href{https://link.aps.org/doi/10.1103/PhysRevB.73.144301}{Thermal
  conductance of interfaces between highly dissimilar materials}, Phys. Rev. B
  73 (2006) 144301.
\newblock \href {https://doi.org/10.1103/PhysRevB.73.144301}
  {\path{doi:10.1103/PhysRevB.73.144301}}.
\newline\urlprefix\url{https://link.aps.org/doi/10.1103/PhysRevB.73.144301}

\bibitem{Dechaumphaidoi:10.1021/nl500127c}
E.~Dechaumphai, D.~Lu, J.~J. Kan, J.~Moon, E.~E. Fullerton, Z.~Liu, R.~Chen,
  \href{https://doi.org/10.1021/nl500127c}{Ultralow thermal conductivity of
  multilayers with highly dissimilar debye temperatures}, Nano Letters 14~(5)
  (2014) 2448--2455, pMID: 24730544.
\newblock \href {https://doi.org/10.1021/nl500127c}
  {\path{doi:10.1021/nl500127c}}.
\newline\urlprefix\url{https://doi.org/10.1021/nl500127c}

\bibitem{HUANG20084470}
M.-J. Huang, T.-M. Chang, C.-K. Liu, C.-K. Yu,
  \href{https://www.sciencedirect.com/science/article/pii/S0017931008001038}{A
  theoretical study of the specific heat and debye temperature of
  low-dimensional materials}, International Journal of Heat and Mass Transfer
  51~(17) (2008) 4470--4479.
\newblock \href {https://doi.org/10.1016/j.ijheatmasstransfer.2008.02.007}
  {\path{doi:10.1016/j.ijheatmasstransfer.2008.02.007}}.
\newline\urlprefix\url{https://www.sciencedirect.com/science/article/pii/S0017931008001038}

\bibitem{Hochbaum2008}
A.~I. Hochbaum, R.~Chen, R.~D. Delgado, W.~Liang, E.~C. Garnett, M.~Najarian,
  A.~Majumdar, P.~Yang, \href{https://doi.org/10.1038/nature06381}{Enhanced
  thermoelectric performance of rough silicon nanowires}, Nature 451~(7175)
  (2008) 163--167.
\newblock \href {https://doi.org/10.1038/nature06381}
  {\path{doi:10.1038/nature06381}}.
\newline\urlprefix\url{https://doi.org/10.1038/nature06381}

\bibitem{RAbd-Shukor_2002}
R.~Abd-Shukor, \href{https://dx.doi.org/10.1088/0953-2048/15/3/330}{Acoustic
  debye temperature and the role of phonons in cuprates and related
  superconductors}, Superconductor Science and Technology 15~(3) (2002) 435.
\newblock \href {https://doi.org/10.1088/0953-2048/15/3/330}
  {\path{doi:10.1088/0953-2048/15/3/330}}.
\newline\urlprefix\url{https://dx.doi.org/10.1088/0953-2048/15/3/330}

\bibitem{BAI2024101384}
Z.~Bai, M.~Bhullar, A.~Akinpelu, Y.~Yao,
  \href{https://www.sciencedirect.com/science/article/pii/S2542529324000609}{Unveiling
  future superconductors through machine learning}, Materials Today Physics 43
  (2024) 101384.
\newblock \href {https://doi.org/https://doi.org/10.1016/j.mtphys.2024.101384}
  {\path{doi:https://doi.org/10.1016/j.mtphys.2024.101384}}.
\newline\urlprefix\url{https://www.sciencedirect.com/science/article/pii/S2542529324000609}

\bibitem{Denault10.1021}
K.~A. Denault, J.~Brgoch, S.~D. Kloß, M.~W. Gaultois, J.~Siewenie, K.~Page,
  R.~Seshadri, \href{https://doi.org/10.1021/acsami.5b00445}{Average and local
  structure, debye temperature, and structural rigidity in some oxide compounds
  related to phosphor hosts}, ACS Applied Materials \& Interfaces 7~(13) (2015)
  7264--7272, pMID: 25815799.
\newblock \href {https://doi.org/10.1021/acsami.5b00445}
  {\path{doi:10.1021/acsami.5b00445}}.
\newline\urlprefix\url{https://doi.org/10.1021/acsami.5b00445}

\bibitem{YANG20191076}
Y.~Yang, L.~Ma, G.-Y. Gan, W.~Wang, B.-Y. Tang,
  \href{https://www.sciencedirect.com/science/article/pii/S0925838819307169}{Investigation
  of thermodynamic properties of high entropy (tanbhftizr)c and (tanbhftizr)n},
  Journal of Alloys and Compounds 788 (2019) 1076--1083.
\newblock \href {https://doi.org/https://doi.org/10.1016/j.jallcom.2019.02.254}
  {\path{doi:https://doi.org/10.1016/j.jallcom.2019.02.254}}.
\newline\urlprefix\url{https://www.sciencedirect.com/science/article/pii/S0925838819307169}

\bibitem{JIANG202015104}
S.~Jiang, L.~Shao, T.-W. Fan, J.-M. Duan, X.-T. Chen, B.-Y. Tang,
  \href{https://www.sciencedirect.com/science/article/pii/S0272884220306647}{Elastic
  and thermodynamic properties of high entropy carbide (hftazrti)c and
  (hftazrnb)c from ab initio investigation}, Ceramics International 46~(10,
  Part A) (2020) 15104--15112.
\newblock \href
  {https://doi.org/https://doi.org/10.1016/j.ceramint.2020.03.045}
  {\path{doi:https://doi.org/10.1016/j.ceramint.2020.03.045}}.
\newline\urlprefix\url{https://www.sciencedirect.com/science/article/pii/S0272884220306647}

\bibitem{NWAOGBO2025101780}
C.~I. Nwaogbo, S.~K. Das, C.~E. Ekuma,
  \href{https://www.sciencedirect.com/science/article/pii/S2542529325001361}{Tunable
  topological phase in 2d scv6sn6 kagome material}, Materials Today Physics 57
  (2025) 101780.
\newblock \href {https://doi.org/https://doi.org/10.1016/j.mtphys.2025.101780}
  {\path{doi:https://doi.org/10.1016/j.mtphys.2025.101780}}.
\newline\urlprefix\url{https://www.sciencedirect.com/science/article/pii/S2542529325001361}

\bibitem{Sahasrabuddhe2026Phonon}
H.~Sahasrabuddhe, J.~Zheng, C.~Lin, A.~Kaplan, T.~Mathis, P.~Huck, G.~Petretto,
  J.~George, N.~Marzari, K.~A. Persson, G.~Hautier, A.~Jain, A high-throughput
  ab initio database of harmonic phonon properties for inorganic crystals
  (2026).
\newblock \href {https://doi.org/https://doi.org/10.26434/chemrxiv.15004632/v1}
  {\path{doi:https://doi.org/10.26434/chemrxiv.15004632/v1}}.

\bibitem{deJong2015}
M.~de~Jong, W.~Chen, T.~Angsten, A.~Jain, R.~Notestine, A.~Gamst, M.~Sluiter,
  C.~Krishna~Ande, S.~van~der Zwaag, J.~J. Plata, C.~Toher, S.~Curtarolo,
  G.~Ceder, K.~A. Persson, M.~Asta,
  \href{https://doi.org/10.1038/sdata.2015.9}{Charting the complete elastic
  properties of inorganic crystalline compounds}, Scientific Data 2~(1) (2015)
  150009.
\newblock \href {https://doi.org/10.1038/sdata.2015.9}
  {\path{doi:10.1038/sdata.2015.9}}.
\newline\urlprefix\url{https://doi.org/10.1038/sdata.2015.9}

\bibitem{ToherPhysRevB.90.174107}
C.~Toher, J.~J. Plata, O.~Levy, M.~de~Jong, M.~Asta, M.~B. Nardelli,
  S.~Curtarolo,
  \href{https://link.aps.org/doi/10.1103/PhysRevB.90.174107}{High-throughput
  computational screening of thermal conductivity, debye temperature, and
  gr\"uneisen parameter using a quasiharmonic debye model}, Phys. Rev. B 90
  (2014) 174107.
\newblock \href {https://doi.org/10.1103/PhysRevB.90.174107}
  {\path{doi:10.1103/PhysRevB.90.174107}}.
\newline\urlprefix\url{https://link.aps.org/doi/10.1103/PhysRevB.90.174107}

\bibitem{ToherPhysRevMaterials.1.015401}
C.~Toher, C.~Oses, J.~J. Plata, D.~Hicks, F.~Rose, O.~Levy, M.~de~Jong,
  M.~Asta, M.~Fornari, M.~Buongiorno~Nardelli, S.~Curtarolo,
  \href{https://link.aps.org/doi/10.1103/PhysRevMaterials.1.015401}{Combining
  the aflow gibbs and elastic libraries to efficiently and robustly screen
  thermomechanical properties of solids}, Phys. Rev. Mater. 1 (2017) 015401.
\newblock \href {https://doi.org/10.1103/PhysRevMaterials.1.015401}
  {\path{doi:10.1103/PhysRevMaterials.1.015401}}.
\newline\urlprefix\url{https://link.aps.org/doi/10.1103/PhysRevMaterials.1.015401}

\bibitem{Morelli2006}
D.~T. Morelli, G.~A. Slack, \href{https://doi.org/10.1007/0-387-25100-6_2}{High
  Lattice Thermal Conductivity Solids}, Springer New York, New York, NY, 2006,
  pp. 37--68.
\newblock \href {https://doi.org/10.1007/0-387-25100-6_2}
  {\path{doi:10.1007/0-387-25100-6_2}}.
\newline\urlprefix\url{https://doi.org/10.1007/0-387-25100-6_2}

\bibitem{LeibfriedSchlomann1954}
G.~Leibfried, E.~Schl{\"o}mann,
  \href{https://worldcat.org/title/46704995}{W{\"a}rmeleitung in elektrisch
  isolierenden kristallen}, Nachrichten der Akademie der Wissenschaften in
  G{\"o}ttingen. Mathematisch-physikalische Klasse. IIa.
  Mathematisch-physikalisch-chemische Abteilung~(4) (1954) 71--93.
\newline\urlprefix\url{https://worldcat.org/title/46704995}

\bibitem{Abdi2010}
H.~Abdi,
  \href{https://wires.onlinelibrary.wiley.com/doi/abs/10.1002/wics.51}{Partial
  least squares regression and projection on latent structure regression (pls
  regression)}, WIREs Computational Statistics 2~(1) (2010) 97--106.
\newblock \href {https://doi.org/https://doi.org/10.1002/wics.51}
  {\path{doi:https://doi.org/10.1002/wics.51}}.
\newline\urlprefix\url{https://wires.onlinelibrary.wiley.com/doi/abs/10.1002/wics.51}

\bibitem{PLSR_explanation_Garthwaite01031994}
P.~H. Garthwaite,
  \href{https://www.tandfonline.com/doi/abs/10.1080/01621459.1994.10476452}{An
  interpretation of partial least squares}, Journal of the American Statistical
  Association 89~(425) (1994) 122--127.
\newblock \href {https://doi.org/10.1080/01621459.1994.10476452}
  {\path{doi:10.1080/01621459.1994.10476452}}.
\newline\urlprefix\url{https://www.tandfonline.com/doi/abs/10.1080/01621459.1994.10476452}

\bibitem{SISSOPhysRevMaterials.2.083802}
R.~Ouyang, S.~Curtarolo, E.~Ahmetcik, M.~Scheffler, L.~M. Ghiringhelli,
  \href{https://link.aps.org/doi/10.1103/PhysRevMaterials.2.083802}{Sisso: A
  compressed-sensing method for identifying the best low-dimensional descriptor
  in an immensity of offered candidates}, Phys. Rev. Mater. 2 (2018) 083802.
\newblock \href {https://doi.org/10.1103/PhysRevMaterials.2.083802}
  {\path{doi:10.1103/PhysRevMaterials.2.083802}}.
\newline\urlprefix\url{https://link.aps.org/doi/10.1103/PhysRevMaterials.2.083802}

\bibitem{Angelopoulos_conformal}
A.~N. Angelopoulos, S.~Bates,
  \href{https://doi.org/10.1561/2200000101}{Conformal prediction: A gentle
  introduction}, Foundations and Trends in Machine Learning 16~(4) (2023)
  494--591.
\newblock \href {https://doi.org/10.1561/2200000101}
  {\path{doi:10.1561/2200000101}}.
\newline\urlprefix\url{https://doi.org/10.1561/2200000101}

\bibitem{Jolliffe2025}
I.~Jolliffe, Principal Component Analysis, Springer Berlin Heidelberg, Berlin,
  Heidelberg, 2025.
\newblock \href {https://doi.org/10.1007/978-3-662-69359-9_483}
  {\path{doi:10.1007/978-3-662-69359-9_483}}.

\bibitem{Hastie2001ESL}
T.~Hastie, R.~Tibshirani, J.~Friedman,
  \href{https://link.springer.com/book/10.1007/978-0-387-21606-5}{The Elements
  of Statistical Learning: Data Mining, Inference, and Prediction}, Springer
  Series in Statistics, Springer, New York, 2001.
\newblock \href {https://doi.org/10.1007/978-0-387-21606-5}
  {\path{doi:10.1007/978-0-387-21606-5}}.
\newline\urlprefix\url{https://link.springer.com/book/10.1007/978-0-387-21606-5}

\bibitem{PhysRevB.54.11169}
G.~Kresse, J.~Furthm\"uller,
  \href{https://link.aps.org/doi/10.1103/PhysRevB.54.11169}{Efficient iterative
  schemes for ab initio total-energy calculations using a plane-wave bvasis
  set}, Phys. Rev. B 54 (1996) 11169--11186.
\newblock \href {https://doi.org/10.1103/PhysRevB.54.11169}
  {\path{doi:10.1103/PhysRevB.54.11169}}.
\newline\urlprefix\url{https://link.aps.org/doi/10.1103/PhysRevB.54.11169}

\bibitem{PhysRevB.50.17953}
P.~E. Bl\"ochl,
  \href{https://link.aps.org/doi/10.1103/PhysRevB.50.17953}{Projector
  augmented-wave method}, Phys. Rev. B 50 (1994) 17953--17979.
\newblock \href {https://doi.org/10.1103/PhysRevB.50.17953}
  {\path{doi:10.1103/PhysRevB.50.17953}}.
\newline\urlprefix\url{https://link.aps.org/doi/10.1103/PhysRevB.50.17953}

\bibitem{PhysRevLett.77.3865}
J.~P. Perdew, K.~Burke, M.~Ernzerhof, Generalized gradient approximation made
  simple, Phys. Rev. Lett. 77~(18) (1996) 3865--3868.
\newblock \href {https://doi.org/10.1103/PhysRevLett.77.3865}
  {\path{doi:10.1103/PhysRevLett.77.3865}}.

\bibitem{WANG2021108033}
V.~Wang, N.~Xu, J.-C. Liu, G.~Tang, W.-T. Geng,
  \href{https://www.sciencedirect.com/science/article/pii/S0010465521001454}{Vaspkit:
  A user-friendly interface facilitating high-throughput computing and analysis
  using vasp code}, Computer Physics Communications 267 (2021) 108033.
\newblock \href {https://doi.org/https://doi.org/10.1016/j.cpc.2021.108033}
  {\path{doi:https://doi.org/10.1016/j.cpc.2021.108033}}.
\newline\urlprefix\url{https://www.sciencedirect.com/science/article/pii/S0010465521001454}

\bibitem{TIAN201293}
Y.~Tian, B.~Xu, Z.~Zhao,
  \href{https://www.sciencedirect.com/science/article/pii/S026343681200042X}{Microscopic
  theory of hardness and design of novel superhard crystals}, International
  Journal of Refractory Metals and Hard Materials 33 (2012) 93--106.
\newblock \href {https://doi.org/https://doi.org/10.1016/j.ijrmhm.2012.02.021}
  {\path{doi:https://doi.org/10.1016/j.ijrmhm.2012.02.021}}.
\newline\urlprefix\url{https://www.sciencedirect.com/science/article/pii/S026343681200042X}

\bibitem{phonopy-phono3py-JPSJ}
A.~Togo, \href{https://doi.org/10.7566/JPSJ.92.012001}{First-principles phonon
  calculations with phonopy and phono3py}, Journal of the Physical Society of
  Japan 92~(1) (2023) 012001.
\newblock \href {https://doi.org/10.7566/JPSJ.92.012001}
  {\path{doi:10.7566/JPSJ.92.012001}}.
\newline\urlprefix\url{https://doi.org/10.7566/JPSJ.92.012001}

\bibitem{PhysRevLett.78.4063}
K.~Parlinski, Z.~Q. Li, Y.~Kawazoe,
  \href{https://link.aps.org/doi/10.1103/PhysRevLett.78.4063}{First-principles
  determination of the soft mode in cubic ${\mathrm{zro}}_{2}$}, Phys. Rev.
  Lett. 78 (1997) 4063--4066.
\newblock \href {https://doi.org/10.1103/PhysRevLett.78.4063}
  {\path{doi:10.1103/PhysRevLett.78.4063}}.
\newline\urlprefix\url{https://link.aps.org/doi/10.1103/PhysRevLett.78.4063}

\bibitem{togo2010thermal}
A.~Togo, L.~Chaput, I.~Tanaka, G.~Hug, First-principles phonon calculations of
  thermal expansion in {Ti$_3$SiC$_2$}, {Ti$_3$AlC$_2$}, and {Ti$_3$GeC$_2$},
  Physical Review B 81 (2010) 174301.
\newblock \href {https://doi.org/10.1103/PhysRevB.81.174301}
  {\path{doi:10.1103/PhysRevB.81.174301}}.

\bibitem{baroni2010qha}
S.~Baroni, P.~Giannozzi, E.~Isaev, Density-functional perturbation theory for
  quasi-harmonic calculations, Reviews in Mineralogy and Geochemistry 71 (2010)
  39--57.
\newblock \href {https://doi.org/10.2138/rmg.2010.71.3}
  {\path{doi:10.2138/rmg.2010.71.3}}.

\bibitem{gruneisen1912theorie}
E.~Gr{\"u}neisen, Theorie des festen zustandes einatomiger elemente, Annalen
  der Physik 344 (1912) 257--306.
\newblock \href {https://doi.org/10.1002/andp.19123441202}
  {\path{doi:10.1002/andp.19123441202}}.

\bibitem{wallace1972thermodynamics}
D.~C. Wallace, Thermodynamics of Crystals, Wiley, New York, 1972.

\bibitem{PhysRevB.91.094306}
A.~Togo, L.~Chaput, I.~Tanaka, Distributions of phonon lifetimes in {Brillouin}
  zones, Phys. Rev. B 91~(9) (2015) 094306.
\newblock \href {https://doi.org/10.1103/PhysRevB.91.094306}
  {\path{doi:10.1103/PhysRevB.91.094306}}.

\bibitem{PhysRevLett.113.185501}
F.~Zhou, W.~Nielson, Y.~Xia, V.~Ozoli\c{n}\v{s}, Lattice anharmonicity and
  thermal conductivity from compressive sensing of first-principles
  calculations, Phys. Rev. Lett. 113~(18) (2014) 185501.
\newblock \href {https://doi.org/10.1103/PhysRevLett.113.185501}
  {\path{doi:10.1103/PhysRevLett.113.185501}}.

\bibitem{PhysRevB.77.144112}
K.~Esfarjani, H.~T. Stokes, Method to extract anharmonic force constants from
  first principles calculations, Phys. Rev. B 77~(14) (2008) 144112.
\newblock \href {https://doi.org/10.1103/PhysRevB.77.144112}
  {\path{doi:10.1103/PhysRevB.77.144112}}.

\bibitem{PhysRevB.110.214302}
A.~Seko, A.~Togo, Projector-based efficient estimation of force constants,
  Phys. Rev. B 110~(21) (2024) 214302.
\newblock \href {https://doi.org/10.1103/PhysRevB.110.214302}
  {\path{doi:10.1103/PhysRevB.110.214302}}.

\bibitem{spglib2024}
A.~Togo, K.~Shinohara, I.~Tanaka, Spglib: a software library for crystal
  symmetry search, Sci. Technol. Adv. Mater.: Methods 4~(1) (2024) 2384822.
\newblock \href {https://doi.org/10.1080/27660400.2024.2384822}
  {\path{doi:10.1080/27660400.2024.2384822}}.

\bibitem{ANDERSON1963909}
O.~L. Anderson,
  \href{https://www.sciencedirect.com/science/article/pii/0022369763900672}{A
  simplified method for calculating the debye temperature from elastic
  constants}, Journal of Physics and Chemistry of Solids 24~(7) (1963)
  909--917.
\newblock \href {https://doi.org/https://doi.org/10.1016/0022-3697(63)90067-2}
  {\path{doi:https://doi.org/10.1016/0022-3697(63)90067-2}}.
\newline\urlprefix\url{https://www.sciencedirect.com/science/article/pii/0022369763900672}

\bibitem{Pathak2025PISR}
S.~Pathak, V.~Dwivedi, A.~Linda, pisr-phonon-genesis: Physics-informed symbolic
  regression for phonon-related property prediction and materials discovery
  [research code],
  \url{https://github.com/Shaswat-qm-researcher/pisr-phonon-genesis} (2025).

\bibitem{Abrahams_10.1063/1.431443}
S.~C. Abrahams, F.~S.~L. Hsu, \href{https://doi.org/10.1063/1.431443}{Debye
  temperatures and cohesive properties}, The Journal of Chemical Physics 63~(3)
  (1975) 1162--1165.
\newblock \href {https://doi.org/10.1063/1.431443}
  {\path{doi:10.1063/1.431443}}.
\newline\urlprefix\url{https://doi.org/10.1063/1.431443}

\bibitem{Slack_10.1063/1.321373}
G.~A. Slack, S.~F. Bartram, \href{https://doi.org/10.1063/1.321373}{Thermal
  expansion of some diamondlike crystals}, Journal of Applied Physics 46~(1)
  (1975) 89--98.
\newblock \href {https://doi.org/10.1063/1.321373}
  {\path{doi:10.1063/1.321373}}.
\newline\urlprefix\url{https://doi.org/10.1063/1.321373}

\bibitem{Bohmhammel_2210650220}
K.~Bohmhammel, P.~Deus, H.~A. Schneider,
  \href{https://onlinelibrary.wiley.com/doi/abs/10.1002/pssa.2210650220}{Specific
  heat, debye temperature, and related properties of compound semiconductors
  aiibivc}, physica status solidi (a) 65~(2) (1981) 563--569.
\newblock \href {https://doi.org/https://doi.org/10.1002/pssa.2210650220}
  {\path{doi:https://doi.org/10.1002/pssa.2210650220}}.
\newline\urlprefix\url{https://onlinelibrary.wiley.com/doi/abs/10.1002/pssa.2210650220}

\bibitem{Specific_heat_CuGaSe2}
K.~Bohmhammel, P.~Deus, G.~K{\"u}hn, W.~M{\"o}ller,
  \href{https://onlinelibrary.wiley.com/doi/abs/10.1002/pssa.2210710225}{Specific
  heat, debye temperature, and belated properties of chalcopyrite
  semiconducting compounds cugase2, cugate2, and cuinte2}, physica status
  solidi (a) 71~(2) (1982) 505--510.
\newblock \href {https://doi.org/https://doi.org/10.1002/pssa.2210710225}
  {\path{doi:https://doi.org/10.1002/pssa.2210710225}}.
\newline\urlprefix\url{https://onlinelibrary.wiley.com/doi/abs/10.1002/pssa.2210710225}

\bibitem{Jacob_PhysRevB.35.8}
I.~Jacob, R.~Moreh, O.~Shahal, A.~Wolf,
  \href{https://link.aps.org/doi/10.1103/PhysRevB.35.8}{Effective and debye
  temperatures of ti in tic, ${\mathrm{tio}}_{2}$, and ${\mathrm{tih}}_{2}$},
  Phys. Rev. B 35 (1987) 8--12.
\newblock \href {https://doi.org/10.1103/PhysRevB.35.8}
  {\path{doi:10.1103/PhysRevB.35.8}}.
\newline\urlprefix\url{https://link.aps.org/doi/10.1103/PhysRevB.35.8}

\bibitem{Gamsjaeger2018}
E.~Gamsj{\"a}ger, M.~Wiessner,
  \href{https://doi.org/10.1007/s00706-017-2117-3}{Low-temperature heat
  capacity and thermodynamic functions described by debye--einstein integrals},
  Monatshefte f{\"u}r Chemie - Chemical Monthly 149~(2) (2018) 357--368.
\newblock \href {https://doi.org/10.1007/s00706-017-2117-3}
  {\path{doi:10.1007/s00706-017-2117-3}}.
\newline\urlprefix\url{https://doi.org/10.1007/s00706-017-2117-3}

\bibitem{YOSHIASA2021126327}
A.~Yoshiasa, M.~Tokuda, G.~Kitahara, K.~Unoki, H.~Isobe, A.~Nakatsuka,
  K.~Sugiyama,
  \href{https://www.sciencedirect.com/science/article/pii/S002202482100302X}{Crystal
  synthesis and debye temperature determination of pdsb2: Usefulness of single
  crystal precise structure analysis}, Journal of Crystal Growth 574 (2021)
  126327.
\newblock \href
  {https://doi.org/https://doi.org/10.1016/j.jcrysgro.2021.126327}
  {\path{doi:https://doi.org/10.1016/j.jcrysgro.2021.126327}}.
\newline\urlprefix\url{https://www.sciencedirect.com/science/article/pii/S002202482100302X}

\bibitem{van_doi:10.1021/acs.jpcc.3c05846}
A.~van Hattem, J.-C. Griveau, E.~Colineau, A.~J.~E. Lefering, R.~J.~M. Konings,
  A.~L. Smith, \href{https://doi.org/10.1021/acs.jpcc.3c05846}{Low-temperature
  heat capacity of cspbi3, cs4pbi6, and cs3bi2i9}, The Journal of Physical
  Chemistry C 127~(46) (2023) 22808--22816.
\newblock \href {https://doi.org/10.1021/acs.jpcc.3c05846}
  {\path{doi:10.1021/acs.jpcc.3c05846}}.
\newline\urlprefix\url{https://doi.org/10.1021/acs.jpcc.3c05846}

\bibitem{hair2019multivariate}
J.~Hair, W.~Black, B.~Babin, R.~Anderson,
  \href{https://books.google.co.in/books?id=0R9ZswEACAAJ}{Multivariate Data
  Analysis}, Cengage, 2019.
\newline\urlprefix\url{https://books.google.co.in/books?id=0R9ZswEACAAJ}

\bibitem{Morris01051991}
M.~D. Morris,
  \href{https://www.tandfonline.com/doi/abs/10.1080/00401706.1991.10484804}{Factorial
  sampling plans for preliminary computational experiments}, Technometrics
  33~(2) (1991) 161--174.
\newblock \href {https://doi.org/10.1080/00401706.1991.10484804}
  {\path{doi:10.1080/00401706.1991.10484804}}.
\newline\urlprefix\url{https://www.tandfonline.com/doi/abs/10.1080/00401706.1991.10484804}

\bibitem{10.1214/aos/1176344552}
B.~Efron, {Bootstrap Methods: Another Look at the Jackknife}, The Annals of
  Statistics 7~(1) (1979) 1 -- 26.
\newblock \href {https://doi.org/10.1214/aos/1176344552}
  {\path{doi:10.1214/aos/1176344552}}.

\bibitem{Budescu1993}
D.~V. Budescu, Dominance analysis: A new approach to the problem of relative
  importance of predictors in multiple regression, Psychological Bulletin
  114~(3) (1993) 542--551.
\newblock \href {https://doi.org/10.1037/0033-2909.114.3.542}
  {\path{doi:10.1037/0033-2909.114.3.542}}.

\bibitem{Debyehttps://doi.org/10.1002/andp.19123441404}
P.~Debye,
  \href{https://onlinelibrary.wiley.com/doi/abs/10.1002/andp.19123441404}{Zur
  theorie der spezifischen wärmen}, Annalen der Physik 344~(14) (1912)
  789--839.
\newblock \href {https://doi.org/https://doi.org/10.1002/andp.19123441404}
  {\path{doi:https://doi.org/10.1002/andp.19123441404}}.
\newline\urlprefix\url{https://onlinelibrary.wiley.com/doi/abs/10.1002/andp.19123441404}

\bibitem{GilvarryPhysRev.102.308}
J.~J. Gilvarry, \href{https://link.aps.org/doi/10.1103/PhysRev.102.308}{The
  lindemann and gr\"uneisen laws}, Phys. Rev. 102 (1956) 308--316.
\newblock \href {https://doi.org/10.1103/PhysRev.102.308}
  {\path{doi:10.1103/PhysRev.102.308}}.
\newline\urlprefix\url{https://link.aps.org/doi/10.1103/PhysRev.102.308}

\bibitem{OQMDSaal2013}
J.~E. Saal, S.~Kirklin, M.~Aykol, B.~Meredig, C.~Wolverton,
  \href{https://doi.org/10.1007/s11837-013-0755-4}{Materials design and
  discovery with high-throughput density functional theory: The open quantum
  materials database (oqmd)}, JOM 65~(11) (2013) 1501--1509.
\newblock \href {https://doi.org/10.1007/s11837-013-0755-4}
  {\path{doi:10.1007/s11837-013-0755-4}}.
\newline\urlprefix\url{https://doi.org/10.1007/s11837-013-0755-4}

\bibitem{OQMDKirklin2015}
S.~Kirklin, J.~E. Saal, B.~Meredig, A.~Thompson, J.~W. Doak, M.~Aykol,
  S.~R{\"u}hl, C.~Wolverton,
  \href{https://doi.org/10.1038/npjcompumats.2015.10}{The open quantum
  materials database (oqmd): Assessing the accuracy of dft formation energies},
  npj Computational Materials 1~(1) (2015) 15010.
\newblock \href {https://doi.org/10.1038/npjcompumats.2015.10}
  {\path{doi:10.1038/npjcompumats.2015.10}}.
\newline\urlprefix\url{https://doi.org/10.1038/npjcompumats.2015.10}

\bibitem{Born_1940}
M.~Born, R.~Fürth, The stability of crystal lattices. iii: An attempt to
  calculate the tensile strength of a cubic lattice by purely static
  considerations, Mathematical Proceedings of the Cambridge Philosophical
  Society 36~(4) (1940) 454–465.
\newblock \href {https://doi.org/10.1017/S0305004100017503}
  {\path{doi:10.1017/S0305004100017503}}.

\bibitem{TOGO20151}
A.~Togo, I.~Tanaka,
  \href{https://www.sciencedirect.com/science/article/pii/S1359646215003127}{First
  principles phonon calculations in materials science}, Scripta Materialia 108
  (2015) 1--5.
\newblock \href
  {https://doi.org/https://doi.org/10.1016/j.scriptamat.2015.07.021}
  {\path{doi:https://doi.org/10.1016/j.scriptamat.2015.07.021}}.
\newline\urlprefix\url{https://www.sciencedirect.com/science/article/pii/S1359646215003127}

\bibitem{Togo_2023}
A.~Togo, L.~Chaput, T.~Tadano, I.~Tanaka,
  \href{https://doi.org/10.1088/1361-648X/acd831}{Implementation strategies in
  phonopy and phono3py}, Journal of Physics: Condensed Matter 35~(35) (2023)
  353001.
\newblock \href {https://doi.org/10.1088/1361-648X/acd831}
  {\path{doi:10.1088/1361-648X/acd831}}.
\newline\urlprefix\url{https://doi.org/10.1088/1361-648X/acd831}

\bibitem{FULTZ2010247}
B.~Fultz,
  \href{https://www.sciencedirect.com/science/article/pii/S0079642509000577}{Vibrational
  thermodynamics of materials}, Progress in Materials Science 55~(4) (2010)
  247--352.
\newblock \href {https://doi.org/https://doi.org/10.1016/j.pmatsci.2009.05.002}
  {\path{doi:https://doi.org/10.1016/j.pmatsci.2009.05.002}}.
\newline\urlprefix\url{https://www.sciencedirect.com/science/article/pii/S0079642509000577}

\bibitem{Hothar2024}
M.~Hothar, L.~Wads{\"o},
  \href{https://doi.org/10.1007/s10973-023-12824-8}{Accurate heat capacity
  determination of solids and liquids using a heat conduction calorimeter},
  Journal of Thermal Analysis and Calorimetry 149~(5) (2024) 2179--2188.
\newblock \href {https://doi.org/10.1007/s10973-023-12824-8}
  {\path{doi:10.1007/s10973-023-12824-8}}.
\newline\urlprefix\url{https://doi.org/10.1007/s10973-023-12824-8}

\bibitem{dove1993introduction}
M.~Dove, \href{https://books.google.com.my/books?id=jpe2aYwF3v0C}{Introduction
  to Lattice Dynamics}, Cambridge Topics in Mineral Physics and Chemistry,
  Cambridge University Press, 1993.
\newline\urlprefix\url{https://books.google.com.my/books?id=jpe2aYwF3v0C}

\bibitem{Horaihttps://doi.org/10.1029/JB075i005p00978}
K.-i. Horai, G.~Simmons,
  \href{https://agupubs.onlinelibrary.wiley.com/doi/abs/10.1029/JB075i005p00978}{An
  empirical relationship between thermal conductivity and debye temperature for
  silicates}, Journal of Geophysical Research (1896-1977) 75~(5) (1970)
  978--982.
\newblock \href {https://doi.org/https://doi.org/10.1029/JB075i005p00978}
  {\path{doi:https://doi.org/10.1029/JB075i005p00978}}.
\newline\urlprefix\url{https://agupubs.onlinelibrary.wiley.com/doi/abs/10.1029/JB075i005p00978}

\bibitem{SLACK1973321}
G.~Slack,
  \href{https://www.sciencedirect.com/science/article/pii/0022369773900929}{Nonmetallic
  crystals with high thermal conductivity}, Journal of Physics and Chemistry of
  Solids 34~(2) (1973) 321--335.
\newblock \href {https://doi.org/https://doi.org/10.1016/0022-3697(73)90092-9}
  {\path{doi:https://doi.org/10.1016/0022-3697(73)90092-9}}.
\newline\urlprefix\url{https://www.sciencedirect.com/science/article/pii/0022369773900929}

\bibitem{PhysRevB.31.2299}
A.~Dunand, H.~D. Flack, K.~Yvon,
  \href{https://link.aps.org/doi/10.1103/PhysRevB.31.2299}{Bonding study of tic
  and tin. i. high-precision x-ray-diffraction determination of the
  valence-electron density distribution, debye-waller temperature factors, and
  atomic static displacements in ${\mathrm{tic}}_{0.94}$ and
  ${\mathrm{tin}}_{0.99}$}, Phys. Rev. B 31 (1985) 2299--2315.
\newblock \href {https://doi.org/10.1103/PhysRevB.31.2299}
  {\path{doi:10.1103/PhysRevB.31.2299}}.
\newline\urlprefix\url{https://link.aps.org/doi/10.1103/PhysRevB.31.2299}

\bibitem{KIM201220}
J.~Kim, S.~Kang,
  \href{https://www.sciencedirect.com/science/article/pii/S0925838812004136}{Elastic
  and thermo-physical properties of tic, tin, and their intermediate
  composition alloys using ab initio calculations}, Journal of Alloys and
  Compounds 528 (2012) 20--27.
\newblock \href {https://doi.org/https://doi.org/10.1016/j.jallcom.2012.02.124}
  {\path{doi:https://doi.org/10.1016/j.jallcom.2012.02.124}}.
\newline\urlprefix\url{https://www.sciencedirect.com/science/article/pii/S0925838812004136}

\bibitem{Wang_Zhao_2014}
J.~Wang, M.~Zhao, S.~F. Jin, D.~D. Li, J.~W. Yang, W.~J. Hu, W.~J. Wang, Debye
  temperature of wurtzite aln determined by x-ray powder diffraction, Powder
  Diffraction 29~(4) (2014) 352–355.
\newblock \href {https://doi.org/10.1017/S0885715614000542}
  {\path{doi:10.1017/S0885715614000542}}.

\bibitem{PROTIK201731}
N.~H. Protik, A.~Katre, L.~Lindsay, J.~Carrete, N.~Mingo, D.~Broido,
  \href{https://www.sciencedirect.com/science/article/pii/S2542529317300743}{Phonon
  thermal transport in 2h, 4h and 6h silicon carbide from first principles},
  Materials Today Physics 1 (2017) 31--38.
\newblock \href {https://doi.org/https://doi.org/10.1016/j.mtphys.2017.05.004}
  {\path{doi:https://doi.org/10.1016/j.mtphys.2017.05.004}}.
\newline\urlprefix\url{https://www.sciencedirect.com/science/article/pii/S2542529317300743}

\bibitem{XU2018722}
W.-W. Xu, F.~Xia, L.~Chen, M.~Wu, T.~Gang, Y.~Huang,
  \href{https://www.sciencedirect.com/science/article/pii/S0925838818328007}{High-temperature
  mechanical and thermodynamic properties of silicon carbide polytypes},
  Journal of Alloys and Compounds 768 (2018) 722--732.
\newblock \href {https://doi.org/https://doi.org/10.1016/j.jallcom.2018.07.299}
  {\path{doi:https://doi.org/10.1016/j.jallcom.2018.07.299}}.
\newline\urlprefix\url{https://www.sciencedirect.com/science/article/pii/S0925838818328007}

\bibitem{LIANG2021117160}
X.~Liang, H.~Wang, C.~Wang,
  \href{https://www.sciencedirect.com/science/article/pii/S1359645421005401}{Lattice
  thermal conductivity of transition metal carbides: Evidence of a strong
  electron-phonon interaction above room temperature}, Acta Materialia 216
  (2021) 117160.
\newblock \href {https://doi.org/https://doi.org/10.1016/j.actamat.2021.117160}
  {\path{doi:https://doi.org/10.1016/j.actamat.2021.117160}}.
\newline\urlprefix\url{https://www.sciencedirect.com/science/article/pii/S1359645421005401}

\bibitem{Williams1998}
W.~S. Williams, \href{https://doi.org/10.1007/s11837-998-0131-y}{The thermal
  conductivity of metallic ceramics}, JOM 50~(6) (1998) 62--66.
\newblock \href {https://doi.org/10.1007/s11837-998-0131-y}
  {\path{doi:10.1007/s11837-998-0131-y}}.
\newline\urlprefix\url{https://doi.org/10.1007/s11837-998-0131-y}

\bibitem{FAHRENHOLTZ201794}
W.~G. Fahrenholtz, G.~E. Hilmas,
  \href{https://www.sciencedirect.com/science/article/pii/S1359646216305139}{Ultra-high
  temperature ceramics: Materials for extreme environments}, Scripta Materialia
  129 (2017) 94--99.
\newblock \href
  {https://doi.org/https://doi.org/10.1016/j.scriptamat.2016.10.018}
  {\path{doi:https://doi.org/10.1016/j.scriptamat.2016.10.018}}.
\newline\urlprefix\url{https://www.sciencedirect.com/science/article/pii/S1359646216305139}

\bibitem{Nolas1999Skutterudites}
G.~S. Nolas, D.~T. Morelli, T.~M. Tritt,
  \href{https://www.annualreviews.org/content/journals/10.1146/annurev.matsci.29.1.89}{Skutterudites:
  A phonon-glass electron crystal approach to advanced thermoelectric energy
  conversion applications}, Annual Review of Materials Research 29 (1999)
  89--116.
\newblock \href {https://doi.org/10.1146/annurev.matsci.29.1.89}
  {\path{doi:10.1146/annurev.matsci.29.1.89}}.
\newline\urlprefix\url{https://www.annualreviews.org/content/journals/10.1146/annurev.matsci.29.1.89}

\bibitem{WANG2024101549}
X.~Wang, G.~Shu, G.~Zhu, J.-S. Wang, J.~Sun, X.~Ding, B.~Li, Z.~Gao,
  \href{https://www.sciencedirect.com/science/article/pii/S2542529324002256}{An
  interpretable formula for lattice thermal conductivity of crystals},
  Materials Today Physics 48 (2024) 101549.
\newblock \href {https://doi.org/https://doi.org/10.1016/j.mtphys.2024.101549}
  {\path{doi:https://doi.org/10.1016/j.mtphys.2024.101549}}.
\newline\urlprefix\url{https://www.sciencedirect.com/science/article/pii/S2542529324002256}

\bibitem{ZHANG201444}
Y.~Zhang, J.~Zhang,
  \href{https://www.sciencedirect.com/science/article/pii/S2214785314000121}{First
  principles study of structural and thermodynamic properties of zirconia},
  Materials Today: Proceedings 1~(1) (2014) 44--54.
\newblock \href {https://doi.org/https://doi.org/10.1016/j.matpr.2014.09.011}
  {\path{doi:https://doi.org/10.1016/j.matpr.2014.09.011}}.
\newline\urlprefix\url{https://www.sciencedirect.com/science/article/pii/S2214785314000121}

\bibitem{YOUNGBLOODTBC1988}
G.~E. YOUNGBLOOD, R.~W. RICE, R.~P. INGEL,
  \href{https://ceramics.onlinelibrary.wiley.com/doi/abs/10.1111/j.1151-2916.1988.tb05856.x}{Thermal
  diffusivity of partially and fully stabilized (yttria) zirconia single
  crystals}, Journal of the American Ceramic Society 71~(4) (1988) 255--260.
\newblock \href
  {https://doi.org/https://doi.org/10.1111/j.1151-2916.1988.tb05856.x}
  {\path{doi:https://doi.org/10.1111/j.1151-2916.1988.tb05856.x}}.
\newline\urlprefix\url{https://ceramics.onlinelibrary.wiley.com/doi/abs/10.1111/j.1151-2916.1988.tb05856.x}

\bibitem{NitinTBC2002}
N.~P. Padture, M.~Gell, E.~H. Jordan,
  \href{https://www.science.org/doi/abs/10.1126/science.1068609}{Thermal
  barrier coatings for gas-turbine engine applications}, Science 296~(5566)
  (2002) 280--284.
\newblock \href {https://doi.org/10.1126/science.1068609}
  {\path{doi:10.1126/science.1068609}}.
\newline\urlprefix\url{https://www.science.org/doi/abs/10.1126/science.1068609}

\bibitem{Stan10.1116/1.581977}
S.~Vepřek, \href{https://doi.org/10.1116/1.581977}{The search for novel,
  superhard materials}, Journal of Vacuum Science \& Technology A 17~(5) (1999)
  2401--2420.
\newblock \href {https://doi.org/10.1116/1.581977}
  {\path{doi:10.1116/1.581977}}.
\newline\urlprefix\url{https://doi.org/10.1116/1.581977}

\bibitem{MAYRHOFER20061032}
P.~H. Mayrhofer, C.~Mitterer, L.~Hultman, H.~Clemens,
  \href{https://www.sciencedirect.com/science/article/pii/S0079642506000119}{Microstructural
  design of hard coatings}, Progress in Materials Science 51~(8) (2006)
  1032--1114.
\newblock \href {https://doi.org/https://doi.org/10.1016/j.pmatsci.2006.02.002}
  {\path{doi:https://doi.org/10.1016/j.pmatsci.2006.02.002}}.
\newline\urlprefix\url{https://www.sciencedirect.com/science/article/pii/S0079642506000119}

\bibitem{Petretto2018}
G.~Petretto, S.~Dwaraknath, H.~P.~C. Miranda, D.~Winston, M.~Giantomassi,
  M.~J. van Setten, X.~Gonze, K.~A. Persson, G.~Hautier, G.-M. Rignanese, \href{https://doi.org/10.1038/sdata.2018.65}{High-throughput
  density-functional perturbation theory phonons for inorganic materials},
  Scientific Data 5~(1) (2018) 180065.
  \newblock \href {https://doi.org/10.1038/sdata.2018.65}
{\path{doi:10.1038/sdata.2018.65}}.
\newline\urlprefix\url{https://doi.org/10.1038/sdata.2018.65}

\bibitem{hill}
R.~Hill, \href{https://doi.org/10.1088/0370-1298/65/5/307}{The elastic
  behaviour of a crystalline aggregate}, Proceedings of the Physical Society.
  Section A 65~(5) (1952) 349--354.
\newblock \href {https://doi.org/10.1088/0370-1298/65/5/307}
  {\path{doi:10.1088/0370-1298/65/5/307}}.
\newline\urlprefix\url{https://doi.org/10.1088/0370-1298/65/5/307}

\bibitem{RevModPhys.73.515}
S.~Baroni, S.~de Gironcoli, A.~Dal Corso, P.~Giannozzi,
  \href{https://link.aps.org/doi/10.1103/RevModPhys.73.515}{Phonons and related
  crystal properties from density-functional perturbation theory}, Reviews of
  Modern Physics 73~(2) (2001) 515--562.
\newblock \href {https://doi.org/10.1103/RevModPhys.73.515}
  {\path{doi:10.1103/RevModPhys.73.515}}.
\newline\urlprefix\url{https://link.aps.org/doi/10.1103/RevModPhys.73.515}

\bibitem{Snyder2008Complex}
G.~J. Snyder, E.~S. Toberer, \href{https://doi.org/10.1038/nmat2090}{Complex
  thermoelectric materials}, Nature Materials 7~(2) (2008) 105--114.
\newblock \href {https://doi.org/10.1038/nmat2090}
  {\path{doi:10.1038/nmat2090}}.
\newline\urlprefix\url{https://doi.org/10.1038/nmat2090}

\bibitem{Horton2025}
M.~K. Horton, P.~Huck, R.~X. Yang, J.~M. Munro, S.~Dwaraknath, A.~M. Ganose,
  R.~S. Kingsbury, M.~Wen, J.~X. Shen, T.~S. Mathis, A.~D. Kaplan, K.~Berket,
  J.~Riebesell, J.~George, A.~S. Rosen, E.~W.~C. Spotte-Smith, M.~J. McDermott,
  O.~A. Cohen, A.~Dunn, M.~C. Kuner, G.-M. Rignanese, G.~Petretto,
  D.~Waroquiers, S.~M. Griffin, J.~B. Neaton, D.~C. Chrzan, M.~Asta,
  G.~Hautier, S.~Cholia, G.~Ceder, S.~P. Ong, A.~Jain, K.~A. Persson,
  \href{https://doi.org/10.1038/s41563-025-02272-0}{Accelerated data-driven
  materials science with the Materials Project}, Nature Materials (2025).
\newblock \href {https://doi.org/10.1038/s41563-025-02272-0}
  {\path{doi:10.1038/s41563-025-02272-0}}.
\newline\urlprefix\url{https://doi.org/10.1038/s41563-025-02272-0}

\end{thebibliography}

\end{document}